\documentclass[11pt]{llncs}
\usepackage{authblk}
\usepackage{amsmath, amssymb, amsfonts}
\usepackage{epsf, graphicx}
\usepackage[english]{babel}
\usepackage{cite}

\usepackage{mathptmx}
\usepackage{helvet}         
\usepackage{courier}        
\usepackage{type1cm}
\usepackage{makeidx}
\usepackage[flushleft]{threeparttable}
\usepackage[bottom]{footmisc}

\usepackage[colorlinks=true,linkcolor=blue,citecolor=blue,urlcolor=blue]{hyperref}
\usepackage{mathrsfs}
\usepackage{caption}
\usepackage{subcaption}
\usepackage{threeparttable}
\usepackage{booktabs}
\usepackage{rotating,booktabs}
\usepackage{ulem}  
\usepackage{indentfirst}
\usepackage{array}
\usepackage{times}
\usepackage[usenames]{color}
\usepackage{psfrag,graphicx}
\usepackage{eso-pic,graphicx}
\usepackage{graphicx}
\usepackage{type1cm}
\usepackage{bm}
\usepackage{float}
\usepackage{multirow}
\usepackage{silence}
\usepackage{color}
\usepackage{tabularx}

\usepackage{booktabs} 

\newcommand{\utwi}[1]{\mbox{\boldmath $ #1$}}

\newcolumntype{z}[1]{D{.}{.}{#1}}

\newcommand{\ignore}[1]{}{}

\makeindex
\usepackage{orcidlink}

\date{}

\begin{document}

\begin{titlepage}

\title{Forecasting the Impact of Economic Indicators on Suicides in Japan: A Comparative Study of Pre-Pandemic, COVID-19, and Post-Pandemic Periods}

\author{Cathy W.S. Chen\inst{1}\orcidlink{0000-0001-8727-8168}\thanks{Email: \email{chenws@fcu.edu.tw}},
        Betty X.Y. Chu\inst{1}\orcidlink{0009-0008-9596-9629},
        Xiaoling Dou\inst{2}\orcidlink{0000-0001-8536-9891}}

\institute{Department of Statistics, Feng Chia University, Taiwan \\
\and Faculty of Science, Japan Women’s University, Japan}

{{\maketitle}}
\setcounter{page}{1}

\begin{abstract}
This study explores the relationship between monthly suicide deaths in Japan and key economic and social factors, focusing on three exogenous variables: the unemployment rate, Consumer Price Index (CPI), and Consumer Confidence Index (CCI). To address the COVID-19 pandemic's impact, we divide the study into three phases: a pre-pandemic in-sample period, a pandemic period, and a post-pandemic period, with the latter two serving as out-of-sample periods. We use Bayesian structural time series (BSTS) models to capture structural changes and time-varying effects. We evaluate eight forecasting models: three BSTS-based models (standard BSTS, BSTS-AR with an autoregressive component, and BSTS-ARX with three exogenous variables), the autoregressive integrated moving average (ARIMA) model and its extension with exogenous variables (ARIMAX), a transfer function model that addresses the impact of the Great East Japan Earthquake, and two machine learning methods, random forest and support vector regression. We assess forecast accuracy using root mean squared error (RMSE), mean absolute scaled error (MASE), and mean absolute percentage error (MAPE). The BSTS-ARX model consistently outperforms the other models across all periods, demonstrating superior predictive accuracy based on these criteria.

\vspace{0.5cm}

\vspace{1.0cm} \noindent{\bf{Keywords:}} Bayesian structural time series models; Markov chain Monte Carlo sampling; suicide; out-of-sample forecasts; expanding window approach; mean absolute scaled error (MASE)
\end{abstract}
\end{titlepage}

\section{Introduction}
Studying a long-term suicide time series is important, as it helps in understanding the impact of different risk factors on suicide data, such as mental health issues, economic, and societal pressures, by observing how these factors correlate with changes in such data across different periods.
It also allows researchers to identify long-term trends, patterns, and cycles in suicide data that can provide insights into how various factors, such as economic conditions, social changes, and public policies, influence suicide data over time. This research focuses on the most recent 16 years of nationwide monthly suicide data in Japan.

Since the enactment of Japan's Basic Law on Suicide Countermeasures in October 2006, there has been significant progress in addressing suicide as a societal issue rather than a personal one.
In June 2007, in line with the Basic Law, the Japan government introduced the General Principles of Suicide Prevention Policy as guidelines for advancing suicide countermeasures. This program targets to prevent suicides and build a society where no one is driven to take their own life, as detailed by the World Health Organization (WHO) \cite{WHO2017}. The Basic Law, revised in 2016, requires local governments to create tailored suicide prevention plans based on regional needs.

Studying Japan's suicide time series is crucial, because it provides insights into the effectiveness of the country's comprehensive suicide prevention policies. By analyzing trends over time, researchers can assess the impact of these policies on reducing suicides and identify areas that require further intervention. Moreover, understanding these patterns assist in the continuous improvement of countermeasures, ensuring that the goal of creating a society where no one is driven to take their own life is progressively realized.

\cite{Yang1992} examines the relationship between suicide rates in the U.S. from 1940 to 1984 and various economic and social factors.
Analyzing the relationship between suicides in Japan and various economic and social factors is essential. Economic downturns, such as recessions or financial crises, are often linked to increases in suicide rates. Factors like unemployment, job insecurity, and financial stress can intensify feelings of hopelessness and contribute to a rise in suicides.
This research thus considers three exogenous variables: unemployment rate, Consumer
Price Index (CPI), and the Consumer Confidence Index (CCI). The unemployment rate is a direct indicator of economic distress, job insecurity, and financial instability.
\cite{Berk2006} conclude that macroeconomic factors - including housing loan interest rates, unemployment rates, days lost to industrial disputes, CPI, gross domestic product, and Consumer Sentiment Index - are significantly associated with suicide rates in Australia during the period from January 1968 to August 2002.

CPI measures inflation by tracking price changes in goods and services. While rising inflation erodes purchasing power, increases living costs, and strains household budgets, potentially leading to financial stress, it also can signal economic growth. The relationship between CPI and suicides is complex and varies; studies show mixed findings. For instance, \cite{Ceccherini-Nelli2011} report an inverse relationship between CPI and female suicide rates in both the UK and the USA. Conversely, \cite{Berk2006} finds a nuanced relationship, where the suicide data among males is negatively associated with increases in CPI, while for females, the association is positively linked.
CCI reflects the overall sentiment of consumers regarding the economic outlook, including their expectations for income, employment, and financial conditions.
These exogenous variables are essential, as they provide a comprehensive view of the economic and psychological factors that may drive fluctuations in monthly suicide counts, helping to identify key areas for intervention and policy response.

Natural disasters, such as earthquakes and tsunamis, are often linked to increased psychological distress and can lead to higher suicide rates. \cite{Mats_2013} examine whether and how natural disasters impact suicide rates in Japan, finding that extremely severe natural disasters tend to increase suicide rates.
\cite{Orui_2015} look at the impact of the 2011 Great East Japan Earthquake and tsunami on suicide rates, focusing on the period from March 2009 to February 2014, particularly in the most affected areas.
COVID-19 is regarded as a global public health disaster due to its unprecedented scale, widespread impact on healthcare systems, economies, and societies worldwide, as well as its profound consequences on mental health, social behavior, and overall well-being.
 The literature highlights the significant psychological and social effects of the COVID-19 pandemic, which are expected to persist over the long term. The pandemic has led to increased distress, anxiety, depression, and insomnia, particularly in vulnerable populations and healthcare professionals \cite{Silva2021}.
  Factors like social isolation, economic difficulties, and fear of contagion have exacerbated mental health issues, leading to a heightened risk of suicide \cite{Sher2020}.
Many studies examine the impact of the COVID-19 pandemic on suicides in Japan \cite{Yoshioka2022, Kikuchi2023, Tanaka_2021}.

In light of the impact of the COVID-19 pandemic, we divided our study period into three phases: pre-pandemic in-sample period (2008–2019), COVID-19 pandemic period (January 2020 – December 2021), and post-pandemic period (January 2022 – June 2024), with the latter two serving as out-of-sample periods. The key difference is that in-sample forecasts use the data the model was trained on, assessing how well they fit known data, while out-of-sample forecasts use a hold-out set (new, unseen data), providing a better measure of the model’s predictive power in real-world scenarios.

We employ a structural time series model, as proposed by \cite{Harvey1990}, to capture structural changes and observe evolving trends over time. The key advantage of this model lies in its ability to adapt to evolving data patterns by decomposing the time series into components such as trend, seasonality, and regression effects. This approach enables a more nuanced and comprehensive understanding of the underlying data dynamics.
Another significant advantage is its practical use, as the model does not require stationarity and allows for the incorporation of exogenous variables directly into the structural time series analysis. This flexibility enhances the model's applicability to a wide range of real data.

We apply an autoregressive integrated moving average (ARIMA) model \cite{Box2008} as a benchmark and extend this by incorporating the ARIMAX model, which includes exogenous variables into the ARIMA framework. This enhancement enables it to capture the influence of external factors on the time series, offering a more detailed analysis than the standard ARIMA model alone.
Furthermore, we enhance our methodology by employing advanced Box-Jenkins modeling techniques \cite{Box_Jenkins}, including the transfer function model (also known as the ARMAX model) and intervention analysis. This study focuses on the 2011 Great East Japan Earthquake and tsunami, which substantially affect our data. We categorize this event as an intervention, essential for analyzing its effects on the time series.

The transfer function models, or ARIMAX models, are particularly effective because they not only capture temporal correlations within the data but also elucidate the causal relationships between the series and external variables. This comprehensive approach allows for a deeper understanding of the factors that influence the series, enhancing our ability to predict and respond to changes effectively. We also incorporate machine learning methods for predictions, including random forest \cite{Breiman2001} and support vector regression (SVR) \cite{Cortes1995}. Both methods have their strengths, with random forest excelling in handling large datasets and providing feature insights, while SVR is powerful in high-dimensional and non-linear settings.

This study adopts an expanding approach for one-step-ahead forecasting that involves progressively increasing the size of the training dataset with each forecast iteration. This method enables the model to learn from newly available data after each forecast, making it more adaptable to evolving data patterns. We assess forecast accuracy using root mean squared error (RMSE), mean absolute scaled error (MASE) proposed by \cite{Hyndman2006}, and mean absolute percentage error (MAPE). Across all periods, the BSTS-ARX model consistently outperforms the others, demonstrating superior predictive accuracy based on RMSE, MASE, and MAPE values.

The remainder of this paper runs as follows. Section 2 introduces the family of structural time series models, along with other competing models and methods, and discusses various forecasting criteria. Section 3 describes the data. Section 4 presents the in-sample and out-of-sample forecast results. Section 5 examines additional factors. Finally, Section 6 concludes the study.

\section{Structural Time Series Model}
Structural time series analysis \cite{Harvey1992} is a method used to model and analyze time series data by decomposing the datapoints into their underlying components, such as trend, seasonality, and noise. The general formula for a structural time series model can be represented as follows:
\begin{eqnarray}
Y_t &=& \mu_t + \alpha_t +  \gamma_t  + \sum_{i=1}^{p} \beta_i X_{i,t-1} + \epsilon_t, \: \: \epsilon_t \sim N(0, \sigma^2_{\epsilon}), \quad t = 1, \dots, T \\
\mu_t &=& \mu_{t-1} + \delta_{t-1} + \eta_t, \quad \eta_t \sim N(0, \sigma^2_{\eta}),\\
\delta_t &=& \delta_{t-1} + \tau_t, \quad \tau_t \sim N(0, \sigma^2_{\tau}),\\
\alpha_t &=& \phi \alpha_{t-1} + \zeta_t, \quad \zeta_t \sim N(0, \sigma^2_{\zeta}),
\end{eqnarray}
where $Y_t$ represents the observed time series (suicide death counts) at time $t$; $\mu_t$ denotes the trend component; $\delta_t$ is the slope component; $\gamma_t$ is the seasonal component; $\beta_i$ is the coefficient of the first-lagged $i$th exogenous variable; and all disturbances are mutually uncorrelated Gaussian white noise.
When $|\phi| < 1$, $\alpha_t$ is an unobserved stationary first order AR(1) series with zero mean.
We define the seasonal effect \(\gamma_t\) for the current period as:
\[
\gamma_t = - \sum_{j=1}^{s-1} \gamma_{t-j} + \omega_t,
\]
where \(\gamma_t\) is determined by the negative sum of the seasonal effects from the previous \(s-1\) periods within the same year, adjusted by the random disturbance \(\omega_t\).

Bayesian Structural Time Series (BSTS) models build on structural time series models by incorporating Bayesian methods to estimate both model parameters and latent states. These models capture the time-varying components of a time series within a state space framework, comprising the observation and state equations (see \cite{SSM} for details). The Kalman filter efficiently estimates the unobserved states in a recursive manner, based on the observed data \cite{Harvey1990}. We refer to the model as BSTS-ARX when it includes exogenous variables, with `X' indicating the external predictors.

State space models offer flexible, independent modeling of different time series components, which makes them highly adaptable to various types of data \cite{Scott_Varian2014}. By leveraging this flexibility, we use Bayesian inference to estimate the unknown parameters and generate one-month-ahead forecasts. Let $\utwi{\theta} = (\sigma_\epsilon^2, \sigma_\eta^2, \sigma_\tau^2$, $\sigma_\zeta^2, \sigma_\omega^2, \utwi{\beta}, \phi)$ denote the vector of unknown parameters, where $\utwi{\beta} = (\beta_1, \dots, \beta_p)'$ represents the coefficients of the exogenous variables.
Given the definition of $\utwi{\theta}$, we specify that each prior for $\sigma_i^2$ in $\utwi{\theta}$ follows an inverse-Gamma distribution, $IG(a, b)$, where $a$ and $b$ represent the shape and scale parameters, respectively.
 We assume that \( \utwi{\beta} \) follows a 3-dimensional multivariate normal distribution, \( \utwi{\beta} \sim N_3(0, V_{\beta}) \), where the mean vector is 0 and the covariance matrix is \( V_{\beta} \). For the parameter \( \phi \), we assume \( \phi \sim N(0, \sigma^2_\phi) \), a normal distribution with mean 0 and variance \( \sigma^2_\phi \), subject to the constraint \( -1 < \phi < 1 \).

A seasonal ARIMA (SARIMA) model effectively handles time series data with recurring patterns by incorporating both non-seasonal and seasonal components. It is represented as ARIMA\((p, d, q)(P, D, Q)_s\), where \(s\) indicates the number of periods per season. The parameters \(P\), \(D\), and \(Q\) denote the autoregressive, differencing, and moving average terms of the seasonal component, respectively. We present the SARIMA model as follows.
\begin{eqnarray}
&&\phi(B) \Phi(B)(1 - B^s)^D (1 - B)^d (Y_t - \mu) = \theta(B) \Theta(B) a_t, \\
&&\phi(B) = (1 - \phi_1 B - \cdots - \phi_p B^p),\:\:
\theta(B) = (1 - \theta_1 B - \cdots - \theta_q B^q), \nonumber \\
&&\Phi(B) = (1 - \Phi_1 B^s - \cdots - \Phi_P B^{sP}), \: \:
\Theta(B) = (1 - \Theta_1 B^s - \cdots - \Theta_Q B^{sQ}),\nonumber
\end{eqnarray}
where $\mu$ represents the mean of the time series $Y_t$, and $\{a_t\}$ is a white noise process, assumed to follow a normal distribution $N(0, \sigma^2)$.

While SARIMA is designed for univariate time series analysis, the transfer function model extends the ARIMA framework to incorporate exogenous variables. These external factors are believed to significantly influence future values of the time series. The general form of a transfer function model with \(k\) inputs is detailed below:
\begin{eqnarray}
&& Y_t = \sum_{i=1}^{k} \frac{\omega_i(B)}{\delta_i(B)} X_{i, t-b_i} + \frac{\theta(B)}{\phi(B)} a_t, \\
&&  \omega_i(B) = (\omega_{i0} - \omega_{i1}B  - \dots - \omega_{is_i}B^{s_i} ),\: \:
 \delta_i(B) = (1 - \delta_{i1}B  - \dots - \delta_{ir_i}B^{r_i}),\nonumber \\
&&  \phi(B) = (1 - \phi_1B - \dots- \phi_pB^p), \: \:
  \theta(B) = (1 - \theta_1B - \dots -\theta_q B^{q}), \nonumber
 \end{eqnarray}
where \(\{a_t\}\) is a white noise process, assumed to follow a normal distribution \(N(0, \sigma^2)\). The delay parameter \(b_i\) denotes the number of periods it takes for \(X_{i,t}\) to start influencing the dependent variable \(Y_t\). This delay parameter is crucial in accurately capturing the dynamics between the input and the output, ensuring that the model reflects the true impact timings of each exogenous variable.

The transfer function model, also known as the ARIMAX model, requires stationarity for accurate predictions. It is essential to confirm that both the target time series \(Y_t\) and each exogenous variable \(X_{i,t}\) exhibit stationarity. This is because non-stationarity may lead to spurious correlations and inaccurate estimates in the model.
 We also incorporate machine learning methods for predictions, including random forest \cite{Breiman2001} and SVR \cite{Cortes1995}. Random forest builds multiple decision trees and averages their predictions, effectively capturing complex interactions between covariates and the target variable. SVR addresses non-linear relationships by transforming data into a higher-dimensional space with kernel functions, finding a hyperplane that best fits the data within a defined error margin.

Comparing forecast performance is crucial for evaluating competing models. To measure forecast accuracy, we rely on MASE and RMSE. MASE is not dependent on the scale of the data, which makes it useful for comparing models across different data periods or datasets with varying scales. Additionally, we report MAPE as a measure of prediction accuracy during the out-of-sample period. MAPE provides a clear percentage error, which is easy to interpret and communicate. The criteria for evaluation are as follows:
\begin{eqnarray}
e_t &=& Y_t-\hat{Y}_t \nonumber\\
\text{RMSE} &=& \sqrt{ \frac{1}{n}  \sum_{t=1}^{n} e_t^2 }\\
\text{MASE} &=&\frac{1}{n-1}\sum_{t=2}^{n} \left| \frac{e_t}{\frac{1}{n-1} \sum_{i=2}^{n} |Y_i - Y_{i-1}|} \right|\\
\text{MAPE}&=& \frac{1}{n}\sum_{t=1}^{n} \left| \frac{e_t}{Y_t} \right|\times 100.
\end{eqnarray}
MASE and MAPE are scale-free, allowing comparison across different datasets or units.
MASE values greater than 1 indicate that the model performs worse than a naive benchmark, while values less than 1 show that the model performs better than the naive forecast. The general guideline for MAPE is that a value below 10\% indicates excellent forecast accuracy. However, MAPE can be problematic when actual values are close to zero; fortunately, this issue does not arise in our study.

\begin{figure}[t!]
    \centering
        \includegraphics[width=\textwidth]{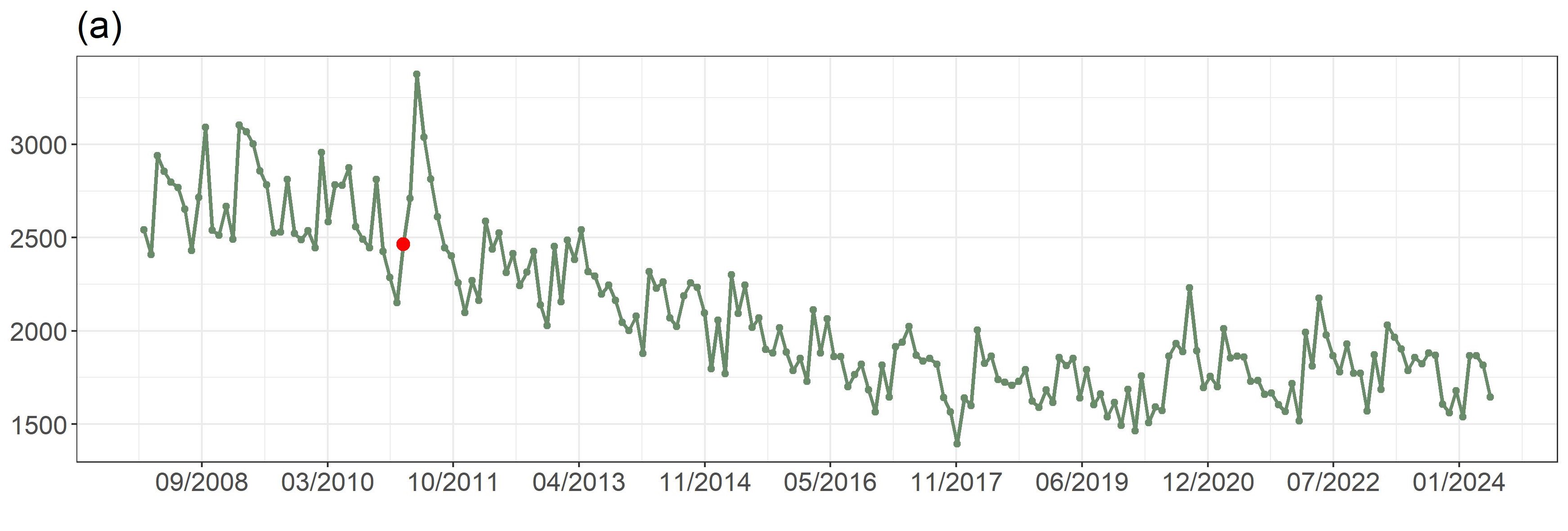}
        \includegraphics[width=\textwidth]{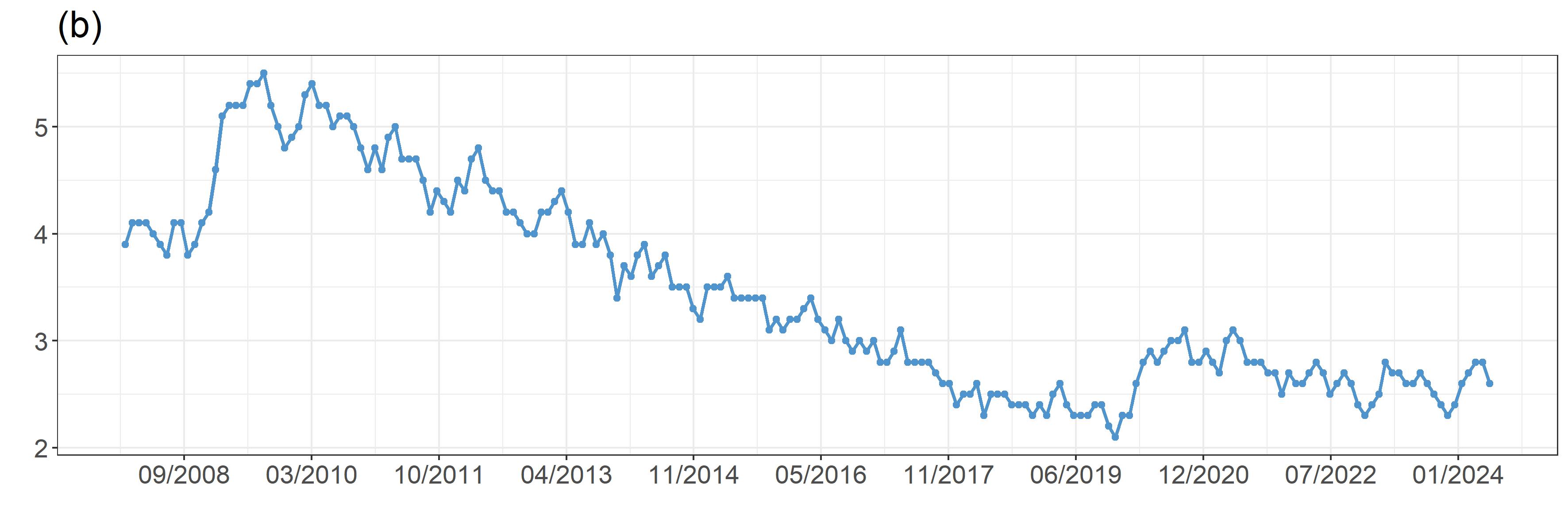}
        \includegraphics[width=\textwidth]{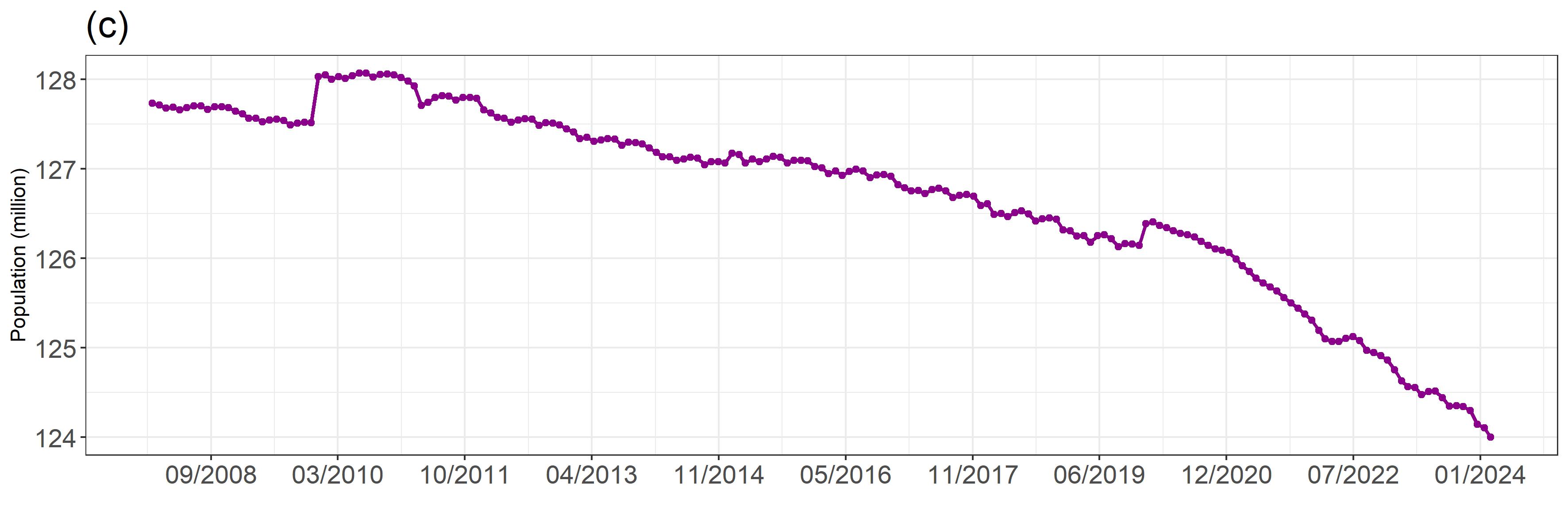}
       \includegraphics[width=\textwidth]{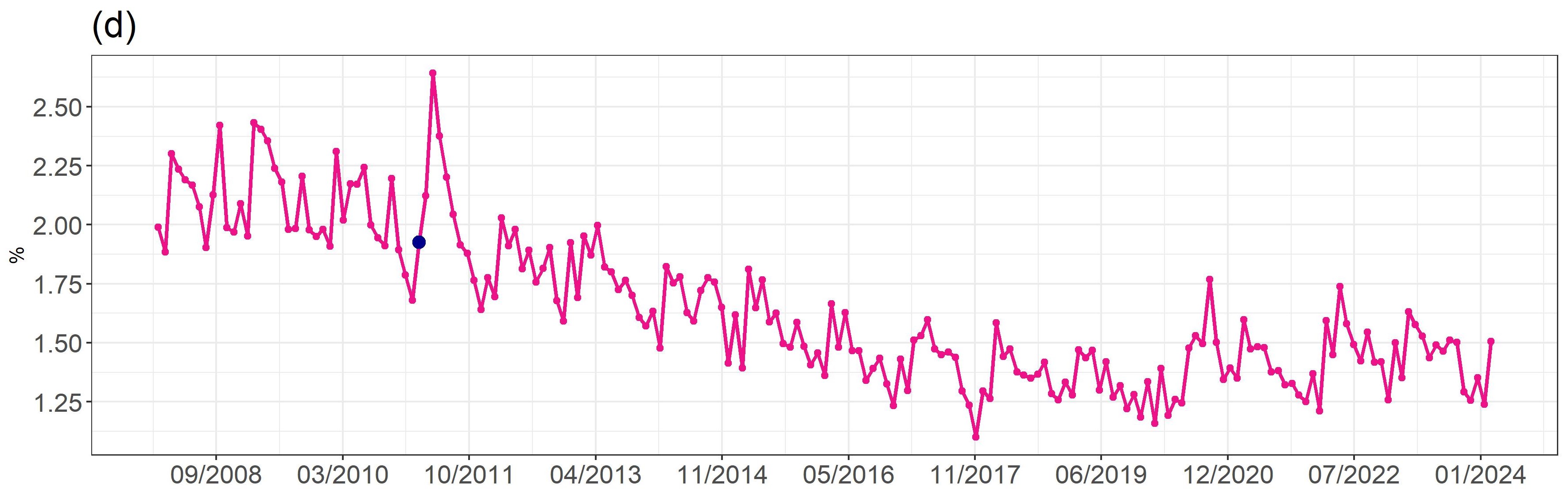}
\caption{\small Monthly data for Japan: (a) Suicide deaths from 2008 to June 2024; (b) Unemployment rate from 2008 to June 2024; (c) Population from 2008 to March 2024; and (d) Suicide rates from 2008 to March 2024. The dot marks the Great East Japan Earthquake on March 11, 2011.} \label{fig1}
\end{figure}

\section{Data}
The monthly suicide data for Japan come from the National Police Agency and span approximately 16 years, from January 2008 to June 2024 (a total of 198 months).
We consider three exogenous variables: the unemployment rate from the Statistics Dashboard, Statistics Bureau, Ministry of Internal Affairs and Communications, CPI from the portal site of office statistics of Japan (e-Stat), and CCI from the Cabinet office  of the Japan government.

Figure \ref{fig1} presents the monthly number of suicides and the unemployment rate in Japan from 2008 to June 2024, along with population and suicide rates available only until March 2024. The overall trend indicates a decline in suicides, with notable peaks around 2011 and 2020.
A blue dot marks the timing of the Great East Japan Earthquake, which occurred on March 11, 2011. This earthquake, the most powerful in Japan's history, generated a tsunami reaching 9.3 meters high and surged up to 10 kilometers inland in flat areas. The disaster resulted in 19,759 deaths, 6,242 injured, and 2,553 missing persons, with over 90\% of the fatalities attributed to drowning. It also caused the Fukushima Daiichi Nuclear Power Plant accident, leading to widespread evacuations \cite{Ishigaki_2013, Fire}.

 Following the March 2011 earthquake, the number of suicide deaths had risen.
We observe another peak in suicides following the onset of the COVID-19 pandemic, presenting a challenge for our study as this period falls outside the sample used for model training. Our predictions for one-month-ahead suicides are based solely on the in-sample data, making it difficult to account for the pandemic's impact.

We observe a similar pattern between monthly number of people who died by suicide and the unemployment rate (Figure \ref{fig1}). Both time series show notable changes around 2011.
The decrease in suicide data seems to mirror the long-term decline in unemployment rates, suggesting a potential relationship between economic conditions and suicide rates. However, the increase in suicides after 2020, despite relatively stable unemployment, indicates other factors, possibly pandemic-related stressors.

The monthly population of Japan in Figure \ref{fig1}(c) has been steadily declining since 2011, dropping from over 127.74 million in 2008 to just below 124.00 million by March 2024. This population decline indicates Japan's demographic challenges, including a rapidly aging population and a low birth rate, which have significant socio-economic implications.
Figure \ref{fig1}(d) illustrates the monthly suicide rate (per 100,000 people) up to March 2024. A blue dot indicates the timing of the Great East Japan Earthquake, highlighting its delayed impact on suicide rates. Given the similar patterns in suicide rates and suicide death counts, including underlying trends and seasonal behaviors, this study focuses solely on suicide death counts for a more direct, count-based analysis.

\begin{figure}
       \includegraphics[width=\textwidth]{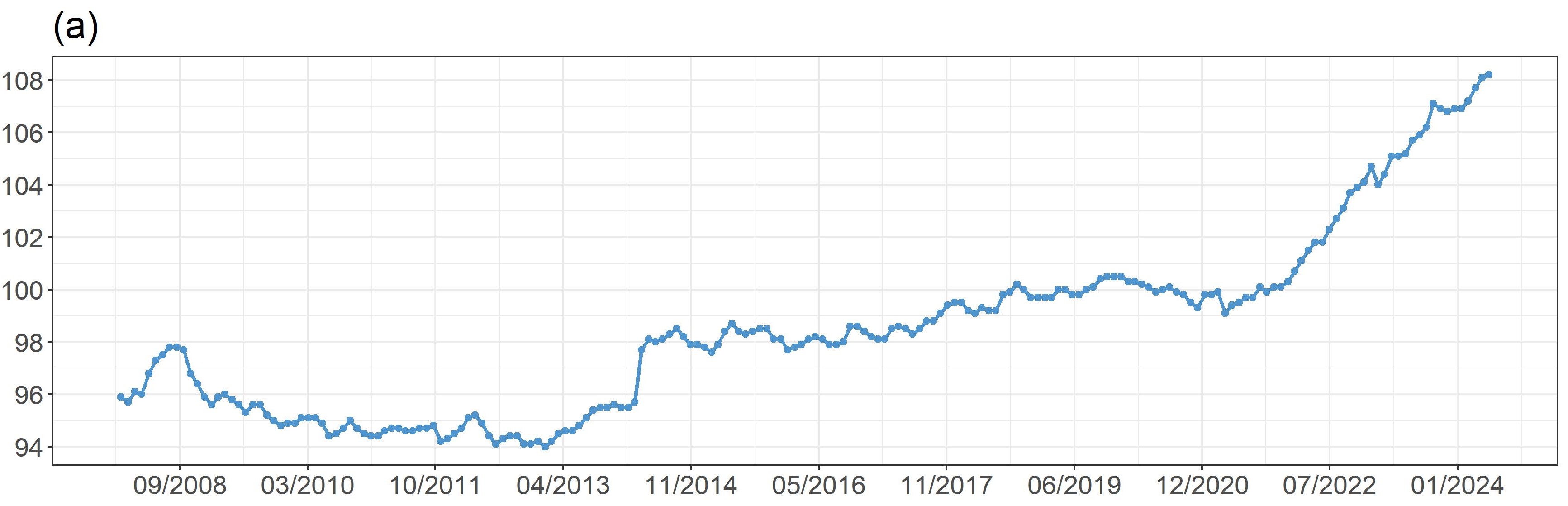}
        \includegraphics[width=\textwidth]{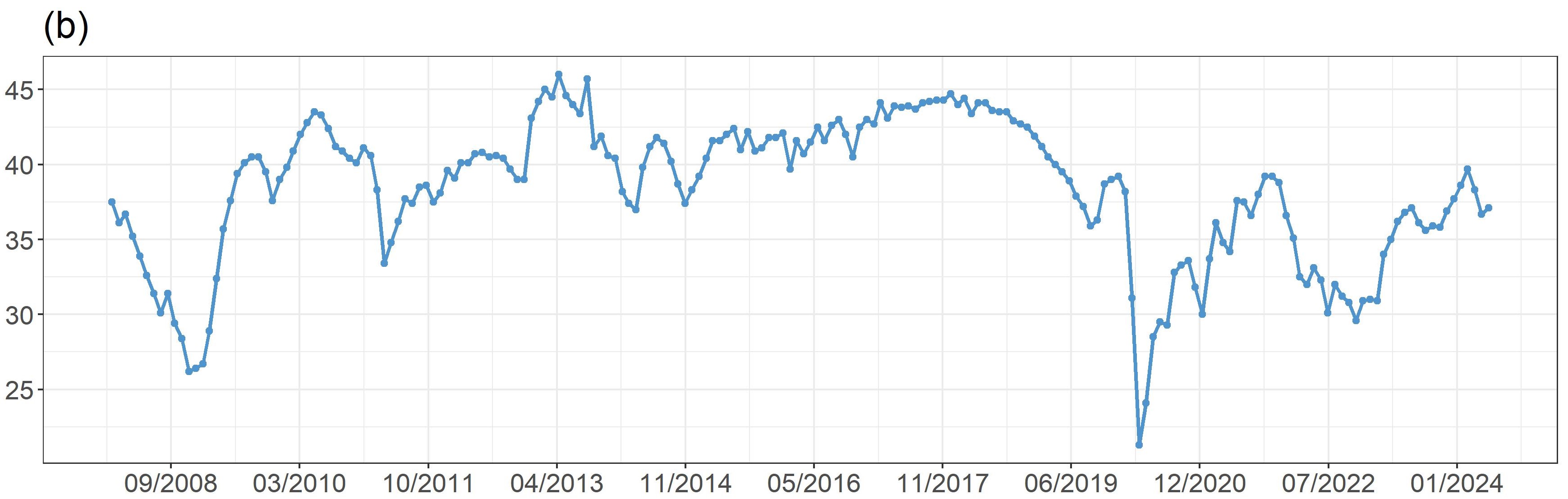}
    \caption{Monthly time series plot from 2008 to 2024: (a) CPI, and (b) CCI.}
    \label{fig2}
\end{figure}

 Figure \ref{fig2} highlights inflation trends through the CPI plot, showing a notable increase in prices over recent years. The same figure also illustrates fluctuations in CCI, with major economic events, such as the pandemic, visibly impacting consumer sentiment, which hit its lowest point in April 2020.
On March 24, Japan and the International Olympic Committee postponed the 2020 Tokyo Olympics, followed by enacting domestic emergency measures \cite{IJID2021}. Prime Minister Shinzo Abe canceled the Golden Week Festival amid the first state of emergency, declared from April 7 to May 29. This likely contributed to the CCI's lowest point in April 2020.

Given the impact of the COVID-19 pandemic, we divide our study period into three segments: pre-pandemic in-sample period (2008–2019), COVID-19 pandemic period (January 2020 – December 2021), and post-pandemic period (January 2022 – June 2024), with the latter two serving as out-of-sample periods. We use an expanding window approach to generate one-month-ahead forecasts, a widely adopted method in time series analysis and forecasting.

Table \ref{Summary} presents summary statistics for monthly suicide deaths and economic indicators (unemployment rate, CPI, and CCI) across four different periods: the full period and the three segments. Notably, there is a decreasing trend in the number of suicide deaths across these periods, which may be attributed to a reduction in population.

For the computational tasks, we fit the BSTS model, generate one-step-ahead forecasts using the `bsts' package in R \cite{Scott2024}, and employ the `forecast' package for the ARIMA model \cite{Hyndman2024}, and use SAS/ETS version 9.4 (proc ARIMA) for the transfer function model.
We utilize the `randomForest' package \cite{Liaw2022} for random forest modeling and the `e1071' package \cite{Meyer2021} for SVR. The training set is progressively expanded, and one observation is forecasted at a time for the test set. This process is repeated iteratively across the entire out-of-sample period using an expanding window approach.

\begin{table}[ht!]
\centering
\caption{\small Summary statistics for monthly suicide deaths and economic indicators from 2008 to 2024, across different time periods}
\tabcolsep=8pt \label{Summary}
\scalebox{0.90}{
\begin{tabular}{lrrrrrr}
\toprule
\textbf{Series} & \textbf{Mean} & \textbf{Std} & \textbf{min} & \textbf{Q1} & \textbf{Q3} & \textbf{max}  \\
\midrule
\textbf{Full period} &&&&&& \\
No. of suicide deaths & 2083.197 & 415.300 & 1395 & 1771.25 & 2411.75 & 3375  \\
Unemployment rate (\%)  & 3.449    & 0.923  & 2.1  & 2.7     & 4.2     & 5.5   \\
CPI  & 98.394   & 3.331  & 94   & 95.5    & 99.9    & 108.1   \\
CCI  & 38.360   & 4.718  & 21.3 & 36.1    & 41.8    & 46     \\
\textbf{Pre-pandemic period} &&&&&& \\
No. of suicide deaths & 2196.215 & 424.710 & 1395   & 1847.5  & 2495.75 & 3375  \\
Unemployment rate (\%)  & 3.729    & 0.927   & 2.1    & 2.975   & 4.4     & 5.5    \\
CPI & 96.915   & 2.000   & 94     & 94.9    & 98.5    & 100.5  \\
CCI & 39.931   & 3.979   & 26.2   & 38.45   & 42.625  & 46    \\
\textbf{COVID-19 period} &&&&&& \\
No. of suicide deaths & 1776.917 & 177.504 & 1464   & 1665.25 & 1872.5  & 2230 \\
Unemployment rate (\%) & 2.731    & 0.211   & 2.3    & 2.6     & 2.8   & 3.1    \\
CPI  & 100.667  & 1.367   & 99.1   & 99.8    & 101.2   & 104.1    \\
CCI  & 33.183   & 4.135   & 21.3   & 30.875  & 36.6    & 39.2   \\
\textbf{Post-pandemic period} &&&&&& \\
No. of suicide deaths & 1791.611 & 140.171 & 1539   & 1679.75 & 1870.25 & 2031  \\
Unemployment rate (\%) & 2.594    & 0.151   & 2.3    & 2.5     & 2.7     & 2.8   \\
CPI & 106.228  & 1.274   & 104    & 105.125 & 107.05  & 108.2 \\
CCI & 36.078   & 2.290     & 30.9   & 35.65   & 37.1    & 39.7 \\
\bottomrule
\end{tabular}
}
\end{table}

\section{Result}
For data analysis, suicide deaths are measured in units of 10. To better understand the dynamics of suicide deaths, we evaluate eight competing models, including two machine learning methods. The models are assessed based on their forecast performance over one in-sample and two out-of-sample periods:
     {(1)} BSTS model: a standard BSTS model,
     {(2)} BSTS-AR: a BSTS model with an AR(1) component,
     {(3)} BSTS-ARX: extends the BSTS-AR model by incorporating three exogenous variables,
     {(4)} SARIMA model: a seasonal ARIMA model  is described as: $(1-B^{12})(Y_t -\mu)=(1-\theta B)(1-\Theta B^{12})a_t$,
     {(5)} SARIMAX: a SARIMA model that includes three exogenous variables,
     {(6)} Transfer function model: a model that incorporates three exogenous variables and an intervention effect to account for the impact of the Great East Japan Earthquake,
     {(7)} Random forest: utilizes a lag-12 of \(Y_t\) and three economic regressors,
     {(8)} SVR: employs a lag-12 of \(Y_t\) along with three economic regressors.

These models are compared to assess their forecasting effectiveness. The specification for the transfer function model, which includes an intervention effect to address the impact of the Great East Japan Earthquake, is detailed as follows:
\begin{eqnarray}\label{TFM2}
&&    Y_t=\mu + \frac{\omega_0}{1 - \delta B} P_{t-2}+ \sum_{i=1}^{3}\beta_i X_{i, t-1} + \frac{(1-\theta B)(1-\Theta B^{12})}{(1-B^{12})}a_t,\\
&& P_t = \begin{cases}
1 & \text{if } t \text{ is in March 2011} \nonumber\\
0 & \text{Otherwise}
\end{cases}
.
\end{eqnarray}
We present the estimated model parameters for the pre-pandemic period as specified in (\ref{TFM2}):
\begin{eqnarray*}
&& \hat{\mu} = -7.570, \: \hat{\theta} = -0.291, \: \hat{\Theta} = 0.916, \: \hat{\omega}_0 = 62.707, \: \hat{\delta} = 0.609, \\
&& \hat{\beta}_1 = 14.475, \: \hat{\beta}_2 = 1.974 \: (\text{p-value } 0.12), \: \hat{\beta}_3 = -0.779, \: \hat{\sigma} = 10.760.
\end{eqnarray*}
The negative estimate of the intercept (\( \hat{\mu} = -7.57 \)) suggests a declining baseline trend in \( Y_t \) over time, assuming no other influences. Furthermore, the substantial magnitude of \( \hat{\omega}_0 = 62.707 \) implies a significant positive onset and gradual decay in suicide deaths, occurring two months after March 2011.
The estimate of \(\hat{\beta}_2\) is not significant at the 5\% level. Removing CPI from \eqref{TFM2} negligibly affects the model's performance, evidenced by minimal changes in the Akaike Information Criterion (AIC) and slight improvements in the Schwarz Bayesian Criterion (SBC).

\begin{table}
\centering
\caption{Covid-19, pre- and post-pandemic period comparison of models}
\label{tab:model}	
\resizebox{\textwidth}{!}{
\begin{tabular}{lccccccccc}
\toprule
\multicolumn{1}{c}{} & \multicolumn{3}{c}{ {Pre-pandemic period}} & \multicolumn{3}{c}{ {COVID-19 period}}&\multicolumn{3}{c}{ {Post-pandemic period}} \\
\cmidrule(lr){2-4} \cmidrule(lr){5-7} \cmidrule(lr){8-10}
 {Model} &  {RMSE} &  {MASE} &  {MAPE}\% &  {RMSE} &  {MASE} &  {MAPE}\% &  {RMSE} &  {MASE} &  {MAPE}\%\\
\midrule
 {BSTS} & 5.005 & 0.228 & 1.740  & 15.816 & 0.978 & 7.211 & 9.980  & 0.519 & 4.412 \\[1.1ex]
 {BSTS-AR} & 1.799 & 0.082 & 0.631  & 15.153 & 0.876 & 6.429 & 9.960  & 0.506 & 4.302 \\[1.1ex]
 {BSTS-ARX} & 1.350  & 0.063 & 0.485  & 14.888 & 0.837 & 6.198 & 9.661  & 0.500 & 4.189 \\[1.1ex]
 {SARIMA}  & 14.130 & 0.638 & 4.663  & 17.653	&	0.963	&	7.201 & 12.125	&	0.625	&	5.211 \\[1.1ex]
 {SARIMAX}  & 12.799 & 0.587 & 4.423  &17.715	&  0.990  & 7.612	& 12.346	&	0.626	&	5.240 \\ [1.1ex]
 {Transfer function model}   & 11.570 & 0.531 & 4.068  &16.513	&	0.987	&	7.683 & 12.092	&	0.598	&	5.026 \\ [1.1ex]
 {SVR}        &12.051	&	0.582	&	4.530	&	20.454	&	1.285	&	9.329	&	13.619	&	0.725	&	6.167	\\
 [1.1ex]
 {Random forest} &14.206	&	0.703	&	5.452	&	19.081	&	1.188	&	8.643	&	13.404	&	0.649	&	5.498	\\
\bottomrule
\end{tabular}}
\end{table}

Table \ref{tab:model} compares the performance of eight models across three periods: pre-pandemic, COVID-19, and post-pandemic, using forecast performance metrics such as RMSE, MASE, and MAPE.
  Our results reveal several key patterns in analyzing the impact of economic indicators on suicide trends.
  Across all periods, the BSTS-ARX model consistently delivers the strongest predictive performance, as reflected in its superior RMSE, MASE, and MAPE values (with MASE values of 0.063, 0.837, and 0.500 for the pre-pandemic, COVID-19, and post-pandemic periods, respectively). This suggests that the inclusion of AR components and exogenous regressors (economic indicators) to improve forecasting accuracy.

  Compared to other SARIMA models, the transfer function model demonstrates significant improvement in the pre-pandemic period and is tailored to address the impact of the Great East Japan Earthquake, rather than the pandemic. All models experienced a general increase in RMSE and MAPE during the COVID-19 period, reflecting the challenge of modeling during volatile and unpredictable times. However, the increase is less pronounced in BSTS-based models, particularly BSTS-AR and BSTS-ARX.

  SVR and random forest models show a decrease in performance during the COVID-19 period compared to other models.
  The results indicate that, although SVR and random forest can handle some complexity in the data, they are not as effective as the BSTS-based models in capturing underlying patterns and trends. This is evident from their MASE values exceeding 1 during the COVID-19 period, indicating that both methods perform worse than a naive forecast.
 Overall, BSTS-ARX is the most reliable and effective model for forecasting in this analysis, consistently delivering the best results across all periods.

\begin{figure}[ht!]
    \begin{center}
        \includegraphics[width=0.9\textwidth]{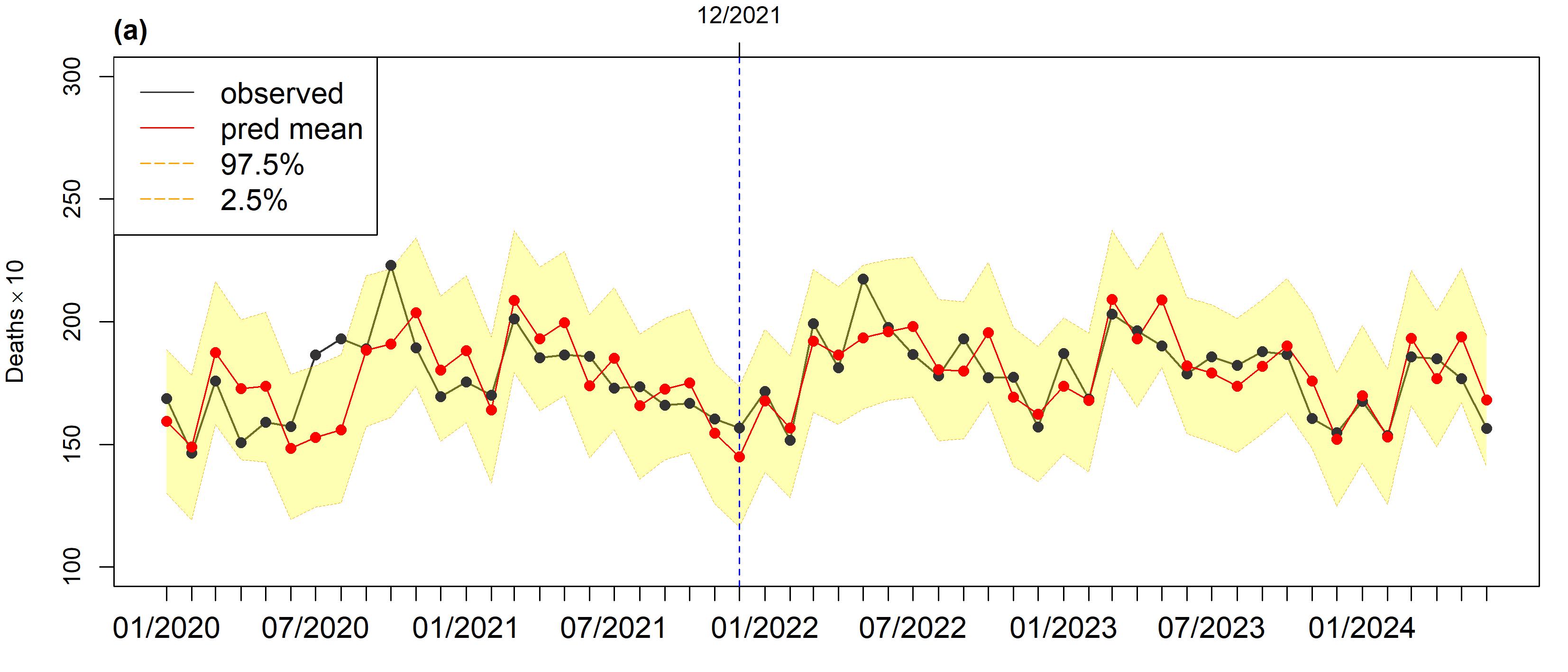}
        \includegraphics[width=0.9\textwidth]{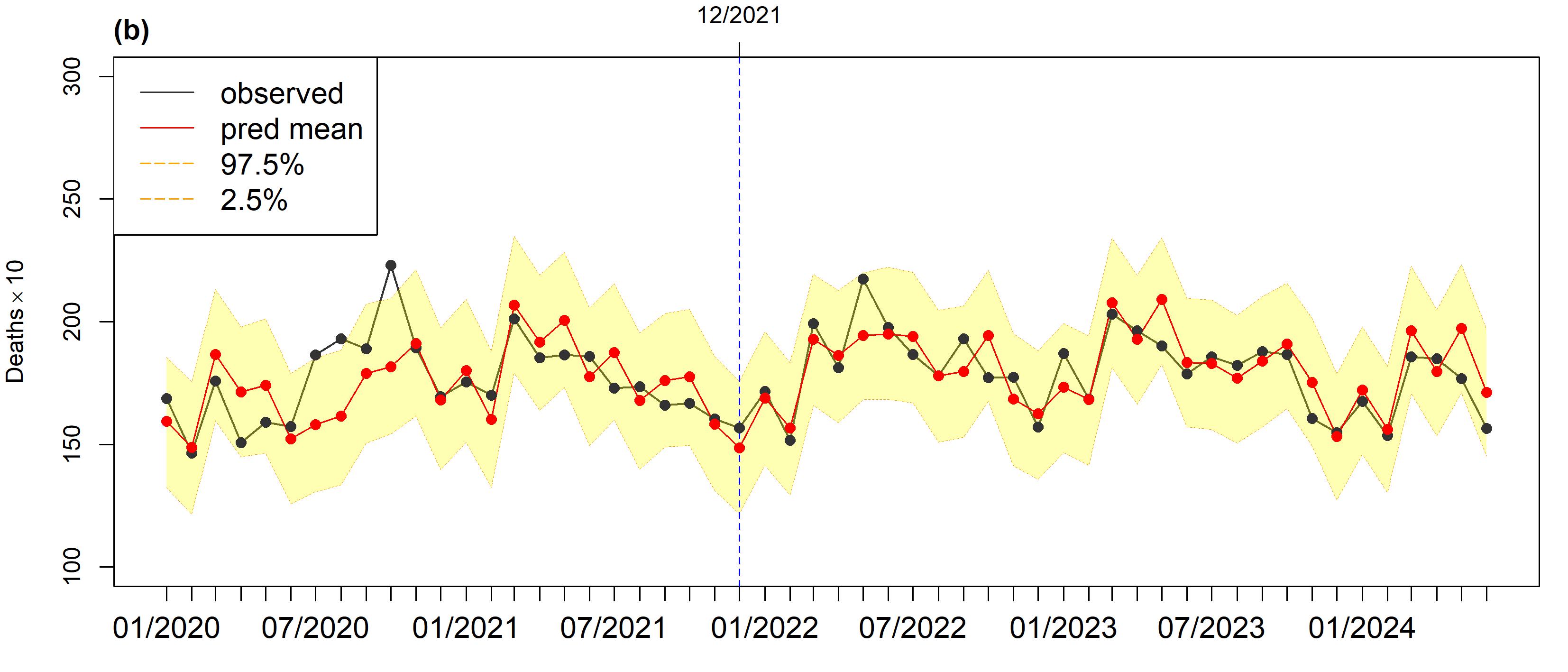}
  \caption{\small One-month-ahead suicide predictions using (a) the BSTS model and (b) the BSTS-AR model, comparing observed values, predicted means, and 95\% prediction intervals.}
    \label{BSTS}
    \end{center}
\end{figure}

\begin{figure}[h!]
\begin{center}
        \includegraphics[width=1.0\textwidth]{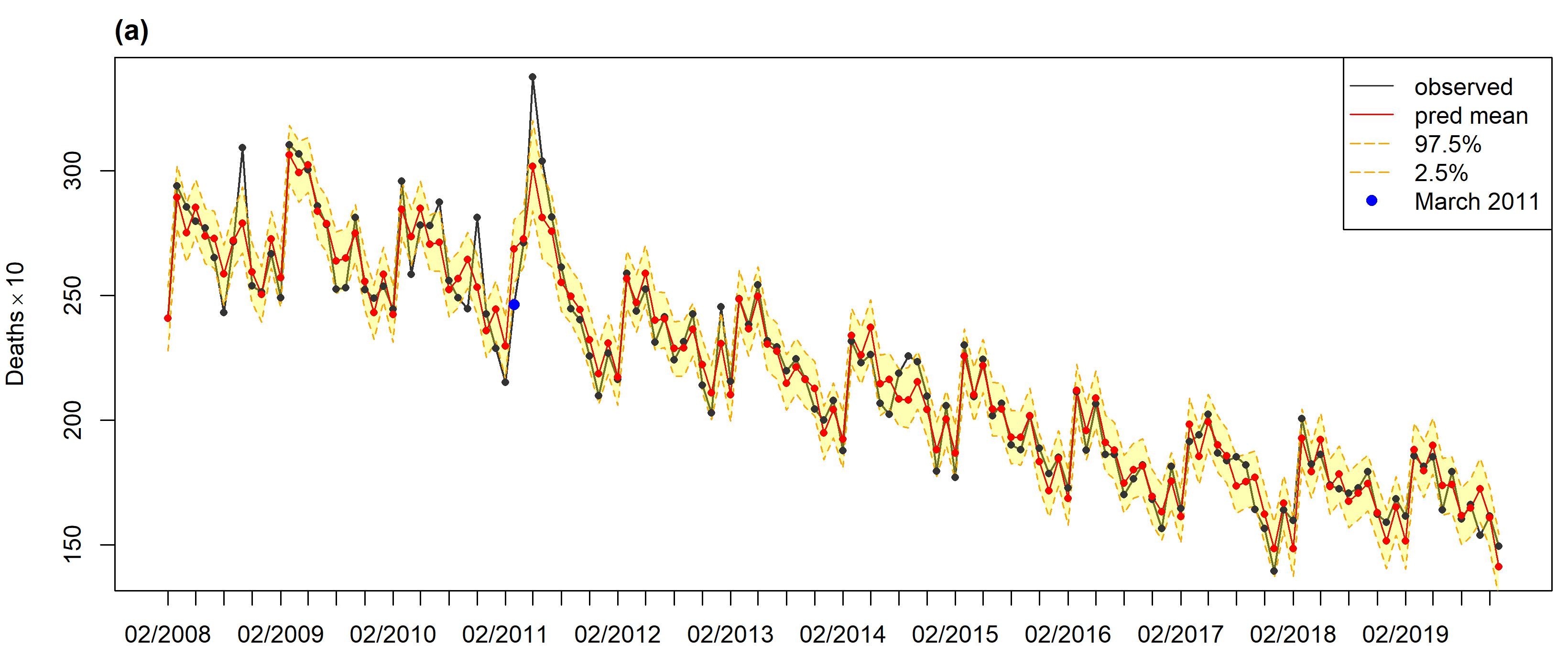}
        \includegraphics[width=0.95\textwidth]{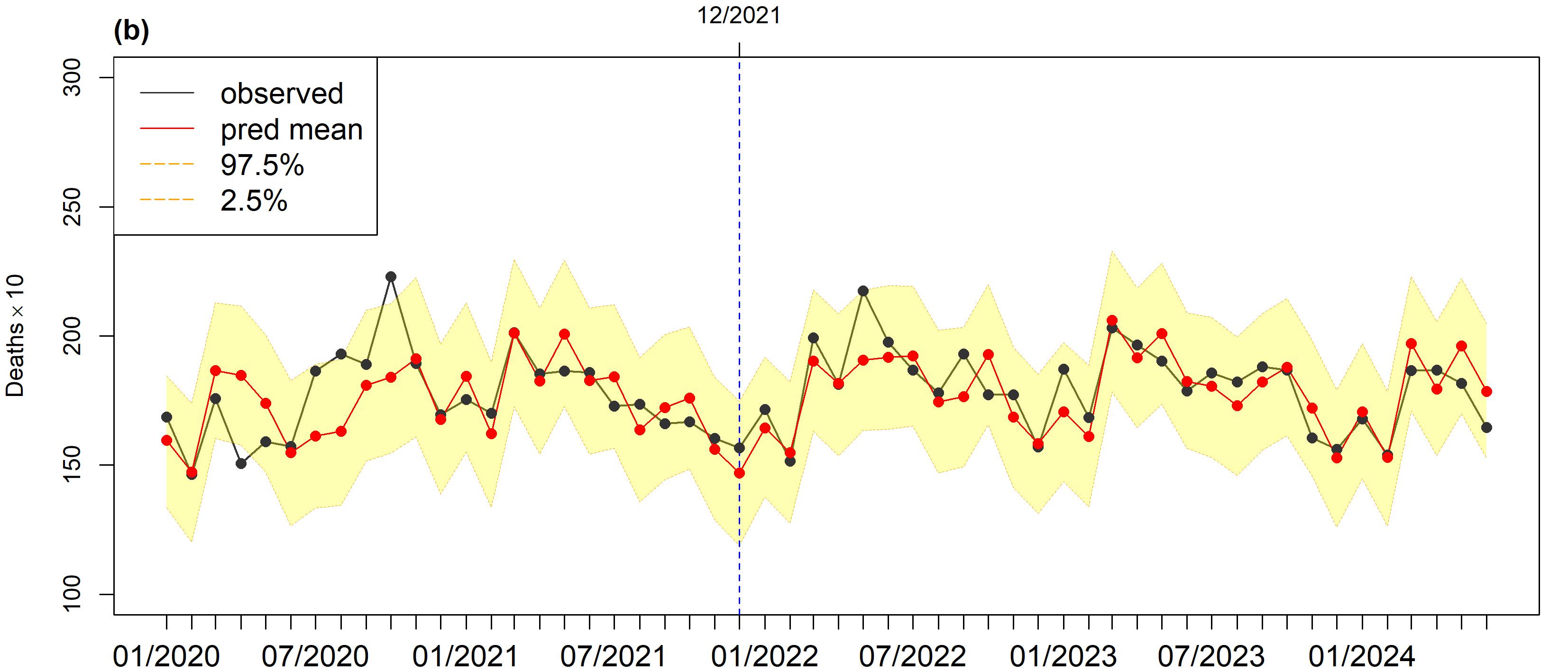}
\caption{\small Suicide predictions using the BSTS-ARX model with three economic indicators, including observed values, predicted means, and 95\% prediction intervals for (a) in-sample and (b) one-month-ahead forecasts.}
\label{BSTS_ARX}

    \end{center}
\end{figure}

\begin{figure}
    \centering
    \begin{subfigure}{0.9\textwidth}
     \captionsetup{justification=raggedright,singlelinecheck=false}
        \caption*{(a) SARIMA model}
        \includegraphics[width=\textwidth]{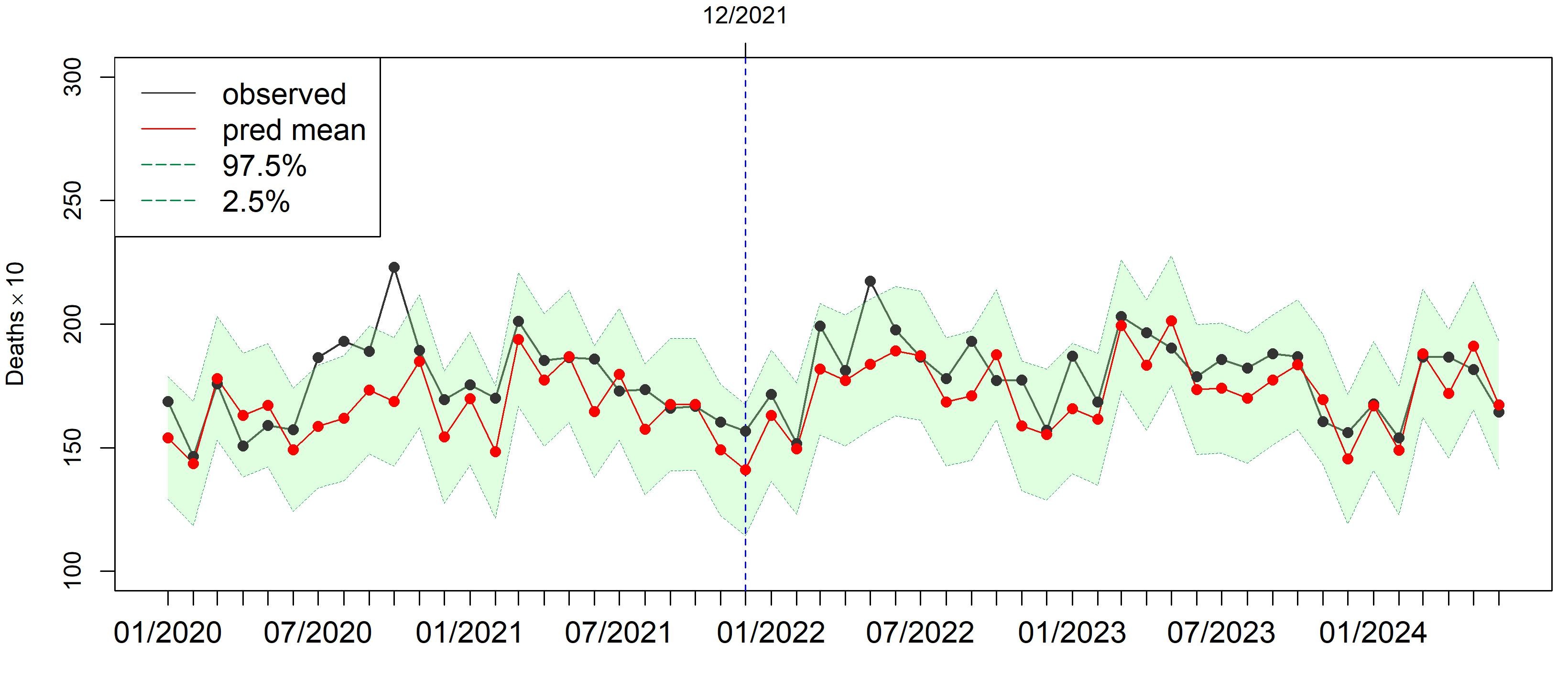}
    \end{subfigure}
     \vspace{-10pt}
    \begin{subfigure}{0.9\textwidth}
     \captionsetup{justification=raggedright,singlelinecheck=false}
        \caption*{(b) SARIMAX model}
        \includegraphics[width=\textwidth]{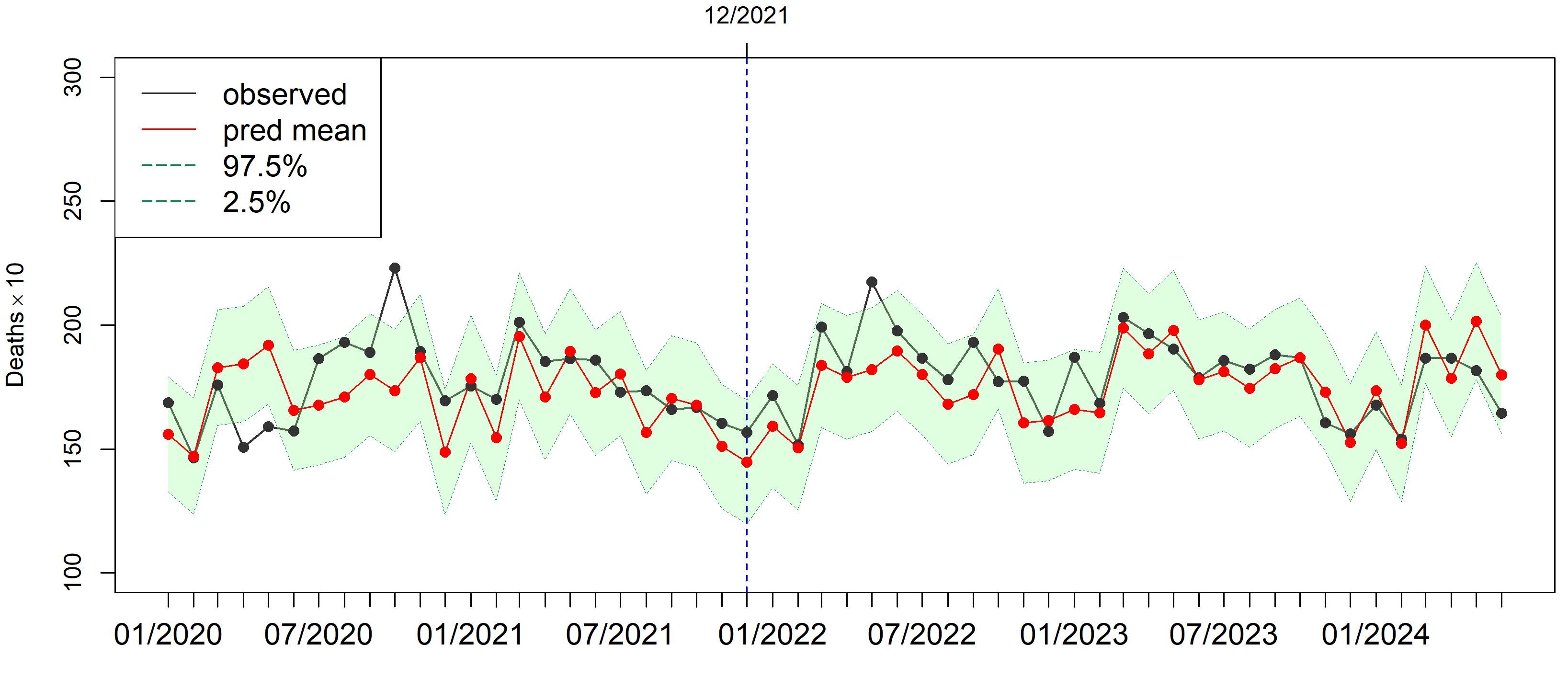}
    \end{subfigure}
    \caption{One-month-ahead suicide predictions using the SARIMA and SARIMAX models, comparing observed values, predictions, and 95\% prediction intervals.}
    \label{ARIMA}
\end{figure}

\begin{figure}[h!]
    \centering
    \begin{subfigure}[t]{0.95\textwidth}
     \captionsetup{justification=raggedright,singlelinecheck=false}
        \caption{In-sample predictions}
        \includegraphics[width=\textwidth]{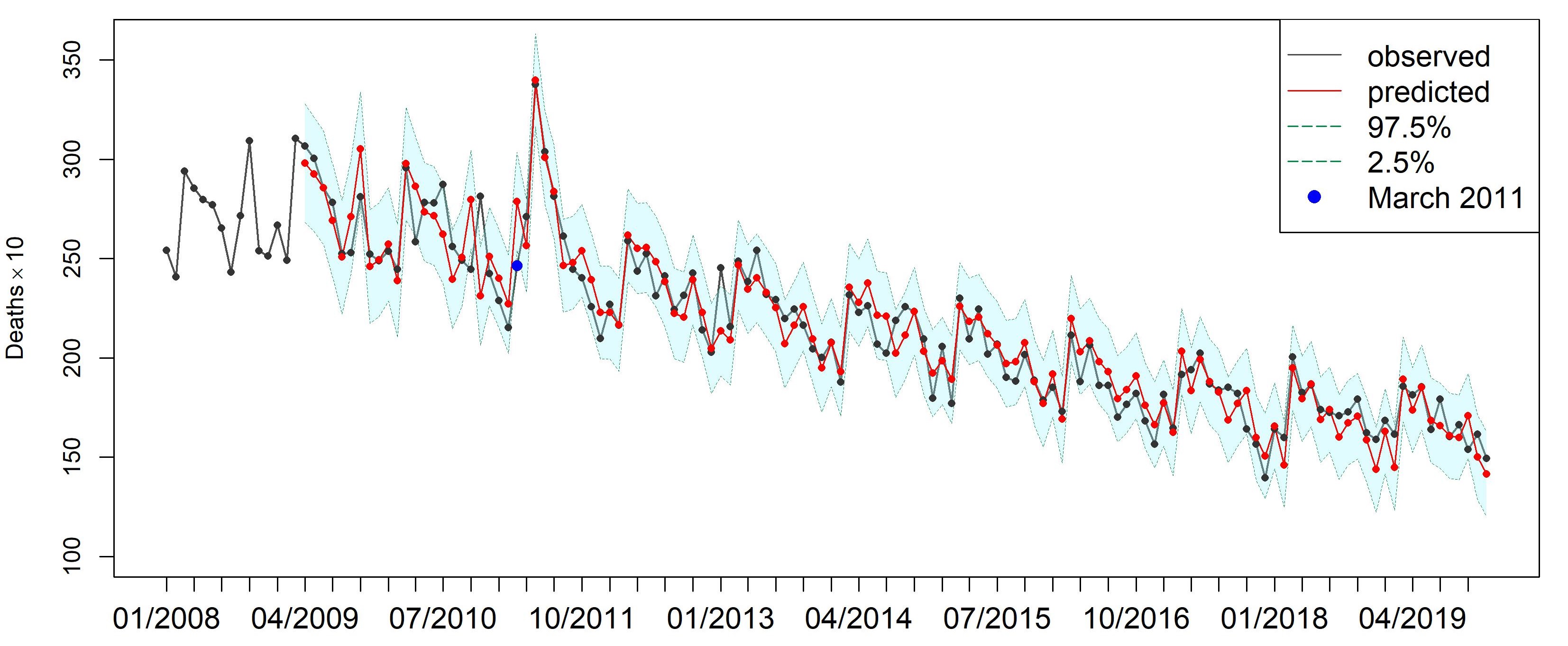}
        \label{fig:a}
    \end{subfigure}
    \begin{subfigure}[t]{0.95\textwidth}
   \captionsetup{justification=raggedright,singlelinecheck=false}
        \caption{One-month-ahead predictions}
        \includegraphics[width=\textwidth]{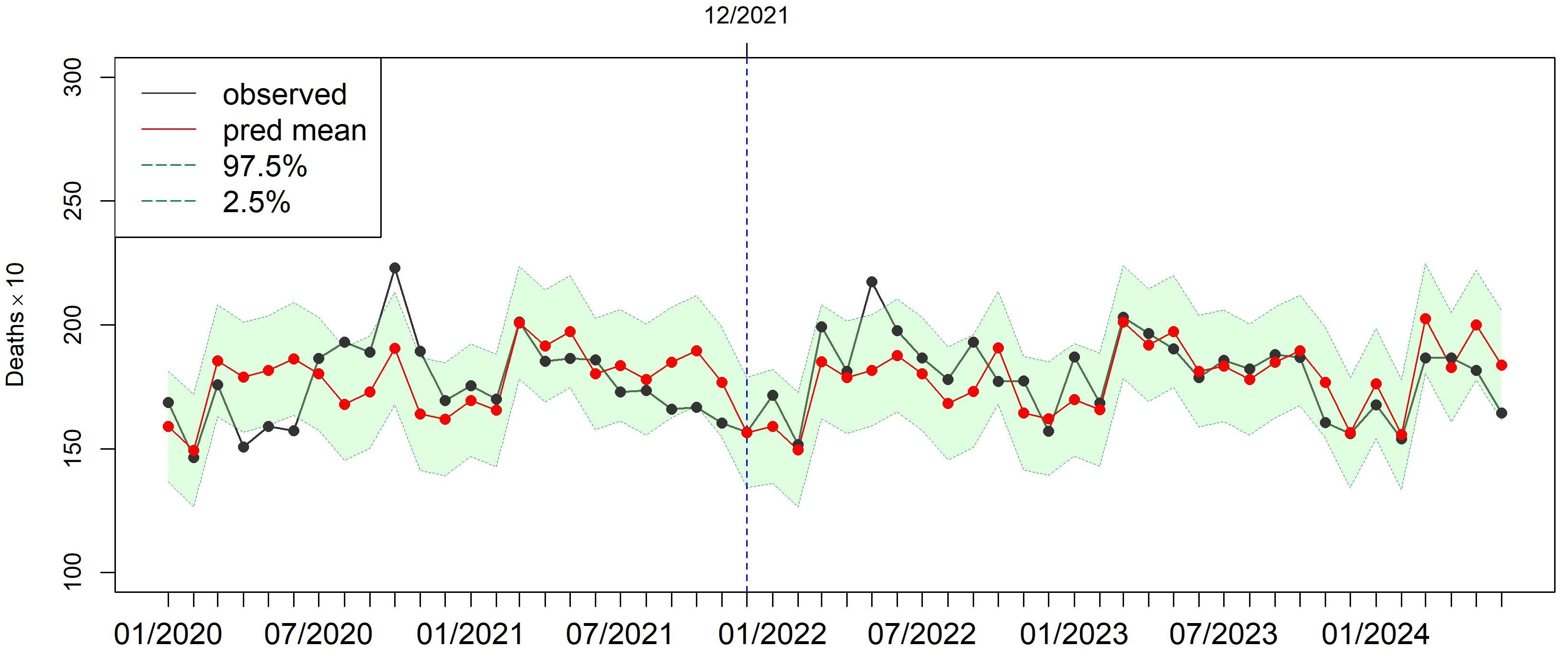}
        \label{fig:b}
    \end{subfigure}
    \vspace{-0.5cm}
    \caption{Predictions of suicide deaths using the transfer function model, including observed values, predictions, and 95\% prediction intervals.}
    \label{TFM}
\end{figure}

Figures \ref{BSTS} - \ref{TFM} display one-month-ahead suicide predictions from the specified models, showing the observed suicide counts, predictions, and 95\% prediction intervals. The inclusion of the AR(1) component in Figure \ref{BSTS}(b) appears to slightly reduce prediction uncertainty compared to the BSTS model, as evidenced by the narrower prediction intervals in the lower plot.
Figure \ref{BSTS_ARX} presents in-sample and one-month-ahead forecasts, with the predicted mean closely tracking the observed values, even without explicitly including the Great East Japan Earthquake in the proposed model. This suggests that the BSTS-ARX model effectively captures the underlying trend. However, some discrepancies arise during the early pandemic period, with the model overpredicting in the initial months and then underpredicting the observed values. This aligns with the decline in suicides followed by an increase observed in the early phase of the public health crisis \cite{Tanaka_2021}.

Figure \ref{ARIMA}, which presents the results from the ARIMA and ARIMAX models, shows wider prediction intervals and higher uncertainty, especially during the COVID-19 pandemic. This comparison highlights that the BSTS-ARX model delivers more accurate forecasts than the other competing models. Meanwhile, Figure \ref{TFM} demonstrates a substantial improvement in the forecasts for the pre-pandemic period due to the inclusion of the intervention effect. The term $\frac{\omega_0}{(1-\delta)}P_{t-2}$ effectively captures the two-month delay in the rapid onset and subsequent gradual decrease of suicide deaths following the Great East Japan Earthquake.

Neither machine learning method is capable of generating prediction intervals.
Although random forest and SVR do not inherently provide prediction intervals, there are some techniques available to estimate them. However, we will not explore these methods, as they fall outside the scope of our study.

In Japan the first and second waves of COVID-19 represent two distinct periods marked by notable surges in infection rates and associated public health interventions (see \cite{Karako_2021} for a detailed discussion).
The first wave began in February 2020 and ended in May. In April 2020, Japan declared a state of emergency as infections surged. The government introduced various restrictions, including the closure of schools, businesses, and public facilities, along with social distancing measures.
The second pandemic wave (July to October 2020) in Japan involves the implementation of localized restrictions and advisories. Regardless of the model used, our forecasts overpredict suicide deaths from March to May during the first wave and underpredict them from July to October during the second wave. These findings align with \cite{Tanaka_2021}, which reports an initial decline in suicides followed by an increase, a pattern known as the pulling-together or honeymoon effect in the literature \cite{Review2013}.

\begin{table}
\centering
\caption{\small Bayesian estimates of BSTS-ARX model with three economic indicators}
\label{tab:estimate}\tabcolsep=14pt
	{\begin{tabular}[l]{@{}lrrrrrrr}
\toprule													
Parameter & Mean & Median & Std & 2.5\% & 97.5\% \\
\midrule
$\sigma^2_{\epsilon}$  & 0.970 & 0.966 & 0.095 & 0.798 & 1.162 \\
$\sigma^2_{\eta}$      & 0.267 & 0.228 & 0.168 & 0.056 & 0.663 \\
$\sigma_\tau^2$       & 0.045 & 0.043 & 0.012 & 0.027 & 0.076 \\
$\phi$                 & 0.682 & 0.689 & 0.139 & 0.391 & 0.929 \\
$\sigma^2_\zeta$        & 0.640 & 0.658 & 0.159 & 0.274 & 0.903 \\
$\sigma_\omega^2$      & 0.024 & 0.015 & 0.022 & 0.004 & 0.088 \\
$\beta_1$ (unemployment rate)             & 1.998 & 1.970 & 0.644 & 0.699 & 3.326 \\
$\beta_2$  (CPI)            & -0.179 & -0.180 & 0.039 & -0.253 & -0.099 \\
$\beta_3$  (CCI)            & -0.060 & -0.061 & 0.049 & -0.153 & 0.036 \\
\bottomrule
\end{tabular}}
\begin{tablenotes} \item{\small The estimates are based on the one-month-ahead forecast procedure for June 2024.} \end{tablenotes}
\end{table}

Table \ref{tab:estimate} displays the Bayesian estimates from the one-month-ahead forecast for June 2024, including posterior means, posterior medians, standard deviations, and 95\% credible intervals.
The estimate of $\phi$ indicates a moderate yet significant autoregressive component in suicide death counts, underscoring the importance of capturing temporal dependence when modeling these trends over time.
The results suggest that the unemployment rate has a significant and strong positive effect on suicide death counts. CPI, on the other hand, shows a negative relationship with suicide deaths, while CCI exhibits a weak and statistically uncertain effect, as its credible interval includes zero. This makes CCI less influential compared to the more robust impacts of the unemployment rate and CPI.

\begin{figure}[b!]
\begin{center}
        \includegraphics[width=0.8\textwidth]{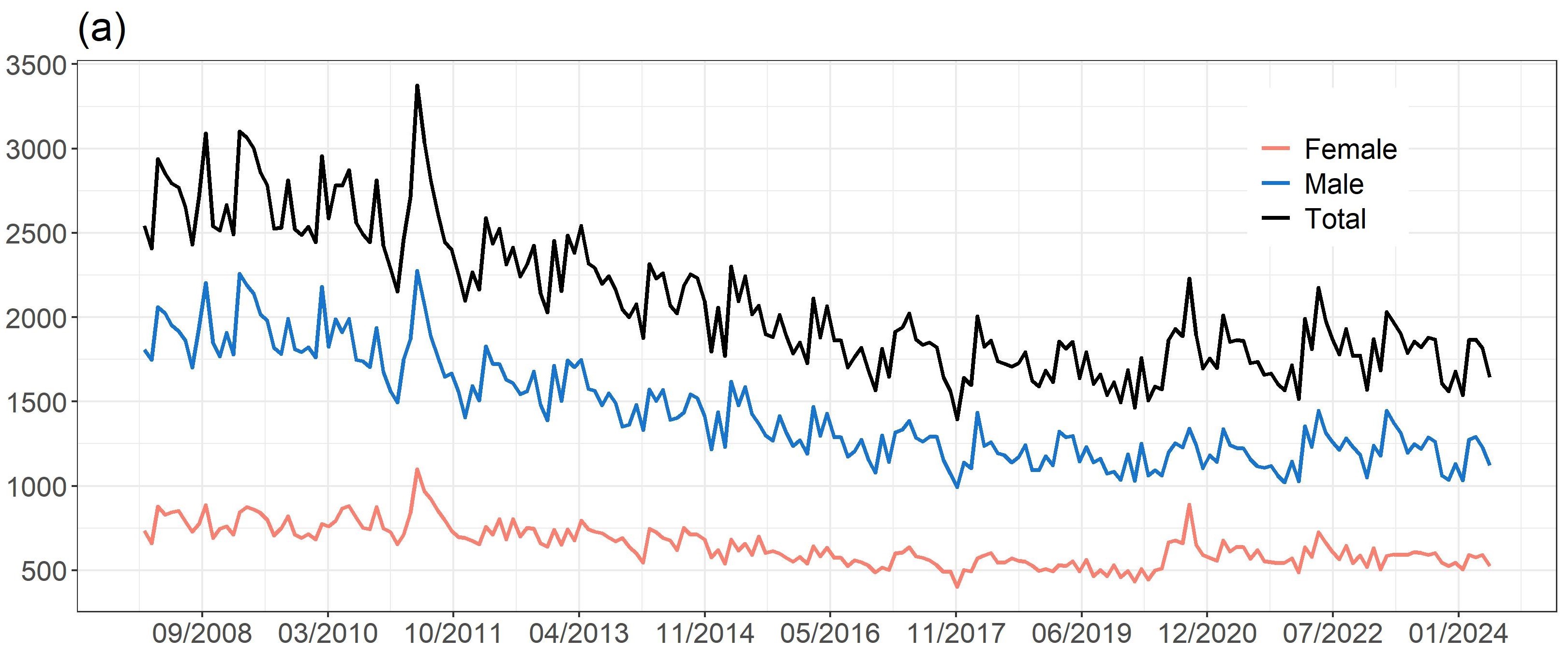}
        \includegraphics[width=0.8\textwidth]{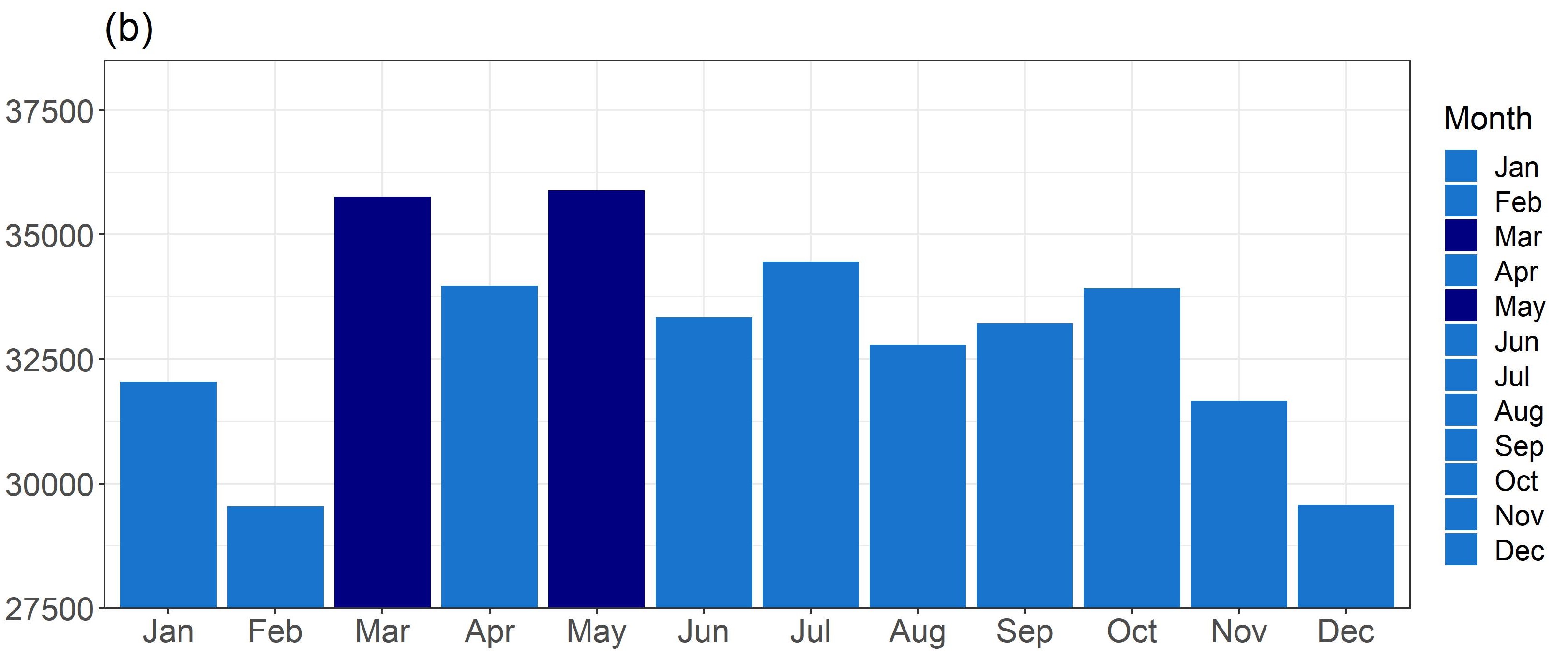}
        \includegraphics[width=0.8\textwidth]{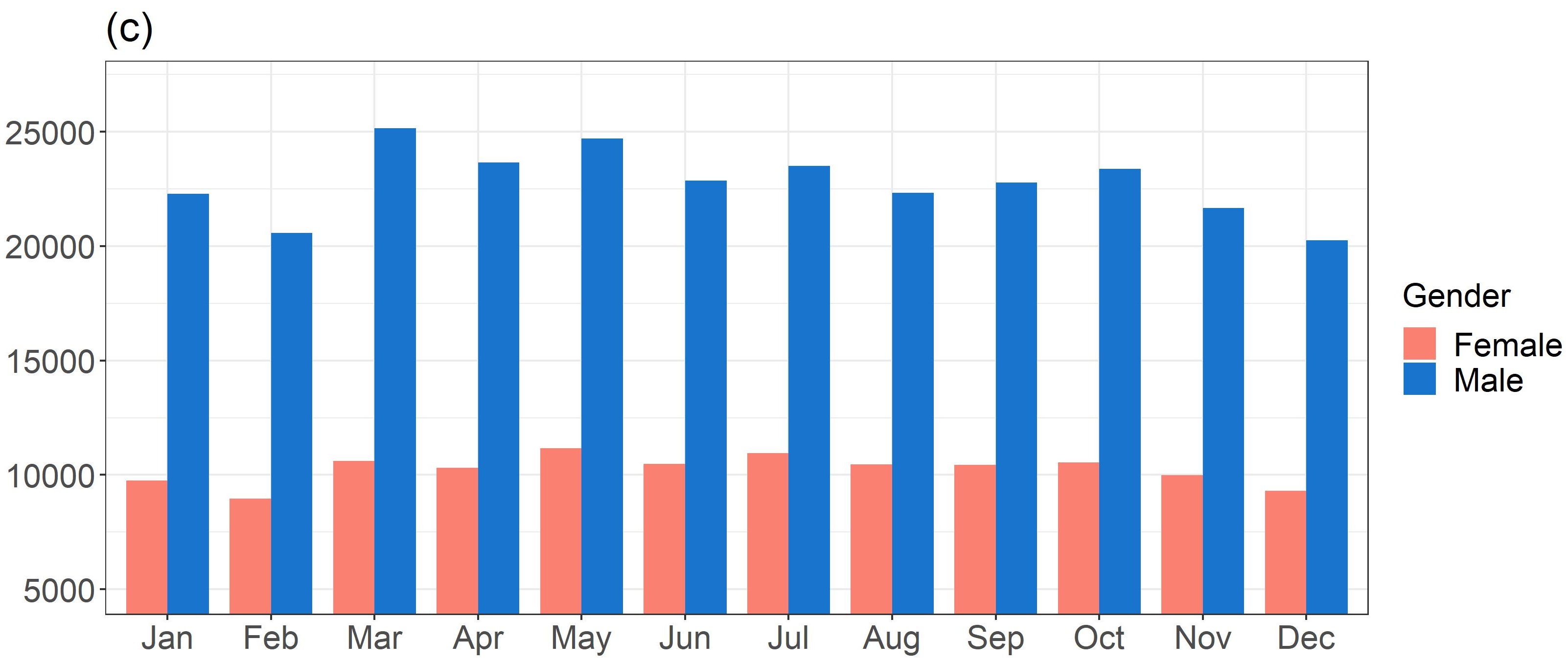}
   \caption{\small (a) Time plot by gender and total, (b) Monthly cumulative suicide deaths, and (c) Gender breakdown from July 2008 to June 2024.}
    \label{Month}
\end{center}
\end{figure}

\section{Discussion}
In addressing gender differences in suicides, Figure \ref{Month}(a) visualizes the suicide counts for males, females, and the total from 2008 to June 2024. Male suicides consistently outnumber female suicides throughout the period. The gap between the two genders is significant and persistent.
 The consistently higher male suicide deaths suggest that men may be more vulnerable to factors like job loss, financial instability, or societal pressures.

The bar chart in Figure \ref{Month}(b) presents the monthly cumulative suicide deaths from July 2008 to June 2024, with each bar corresponding to a different month.
The months of March and May stand out with much higher cumulative suicide counts compared to other months.
This could be indicative of seasonal or cultural factors specific to these months, such as fiscal year-end stress (March is the end of the fiscal year in Japan). February and December have noticeably lower suicide counts. This could be due to February having fewer days, which naturally lead to lower cumulative counts.
Overall, the data highlight a seasonal pattern with peaks in the spring (March and May), followed by a steady decline toward the end of the year, particularly in December.
Figure \ref{Month}(c) underscores a consistent gender disparity in suicide deaths, with males exhibiting significantly higher suicide counts across all months. Additionally, seasonal variations appear to affect both genders. There are noticeable peaks in the spring and lower counts at the end of the year.

\begin{figure}[t]
\begin{center}
        \includegraphics[width=0.8\textwidth]{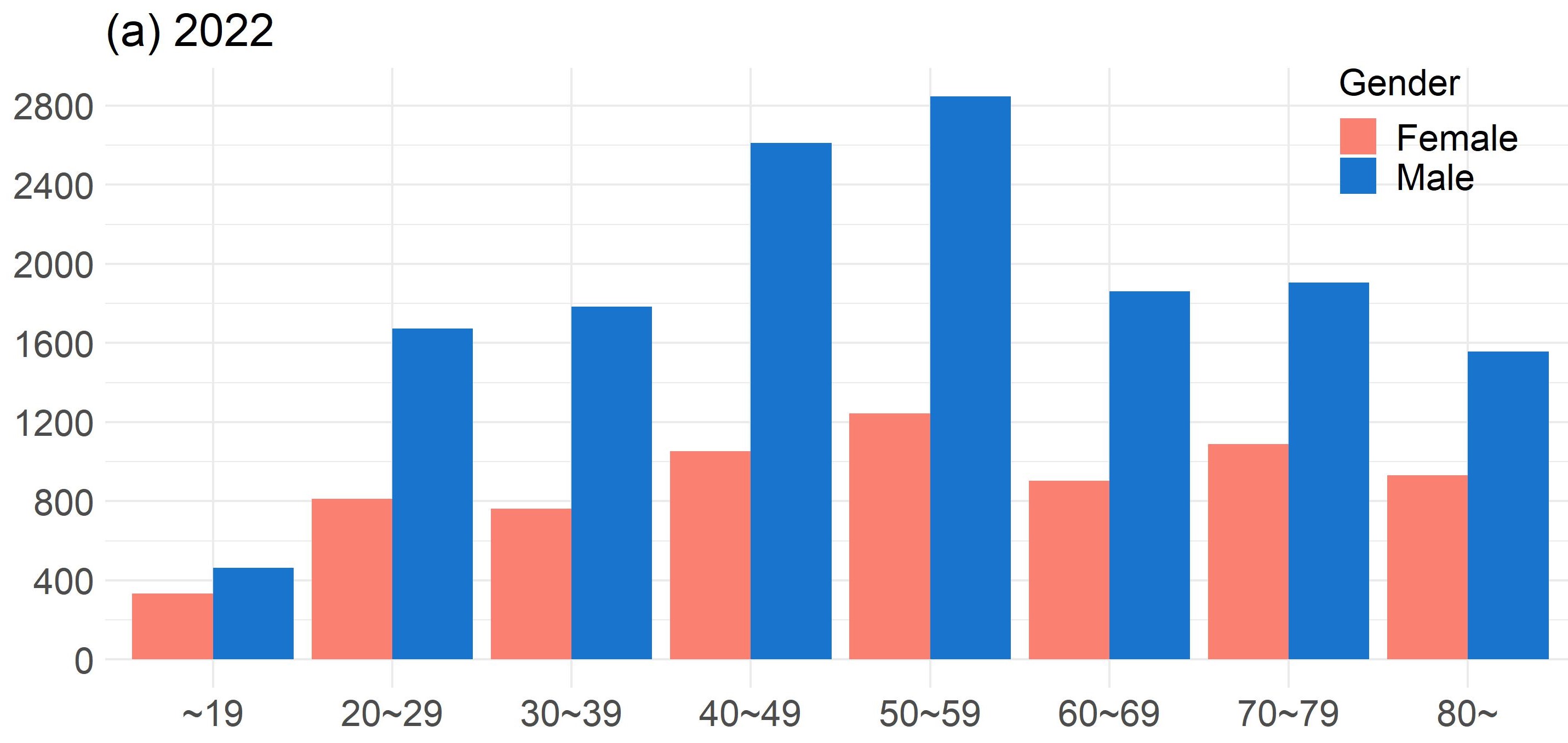}
         \includegraphics[width=0.8\textwidth]{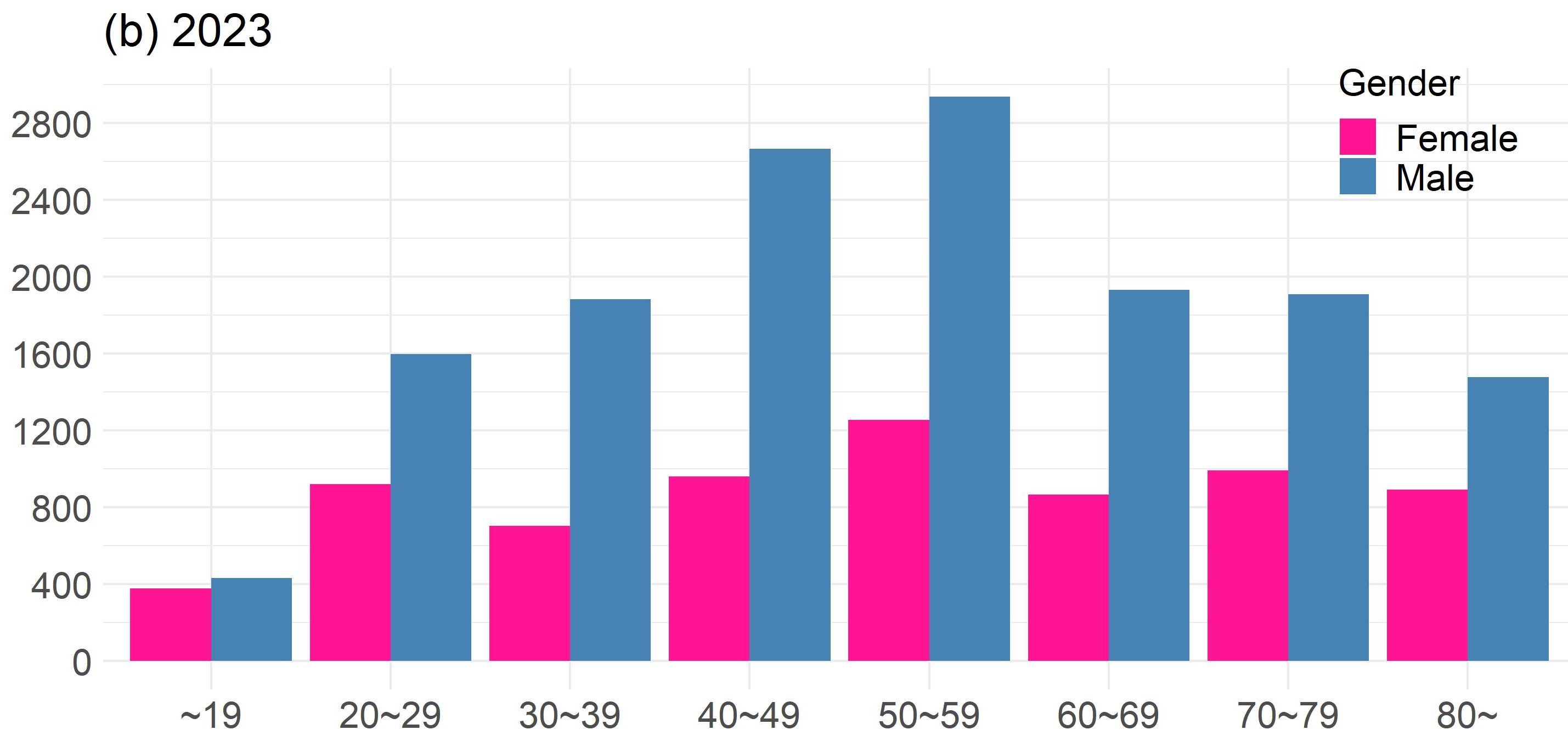}
   \caption{\small Age group distribution of suicide deaths: (a) 2022 (Reiwa 4); (b) 2023 (Reiwa 5).}
    \label{Age}
\end{center}
\end{figure}

\begin{figure}
\begin{center}
    \includegraphics[width=0.8\textwidth]{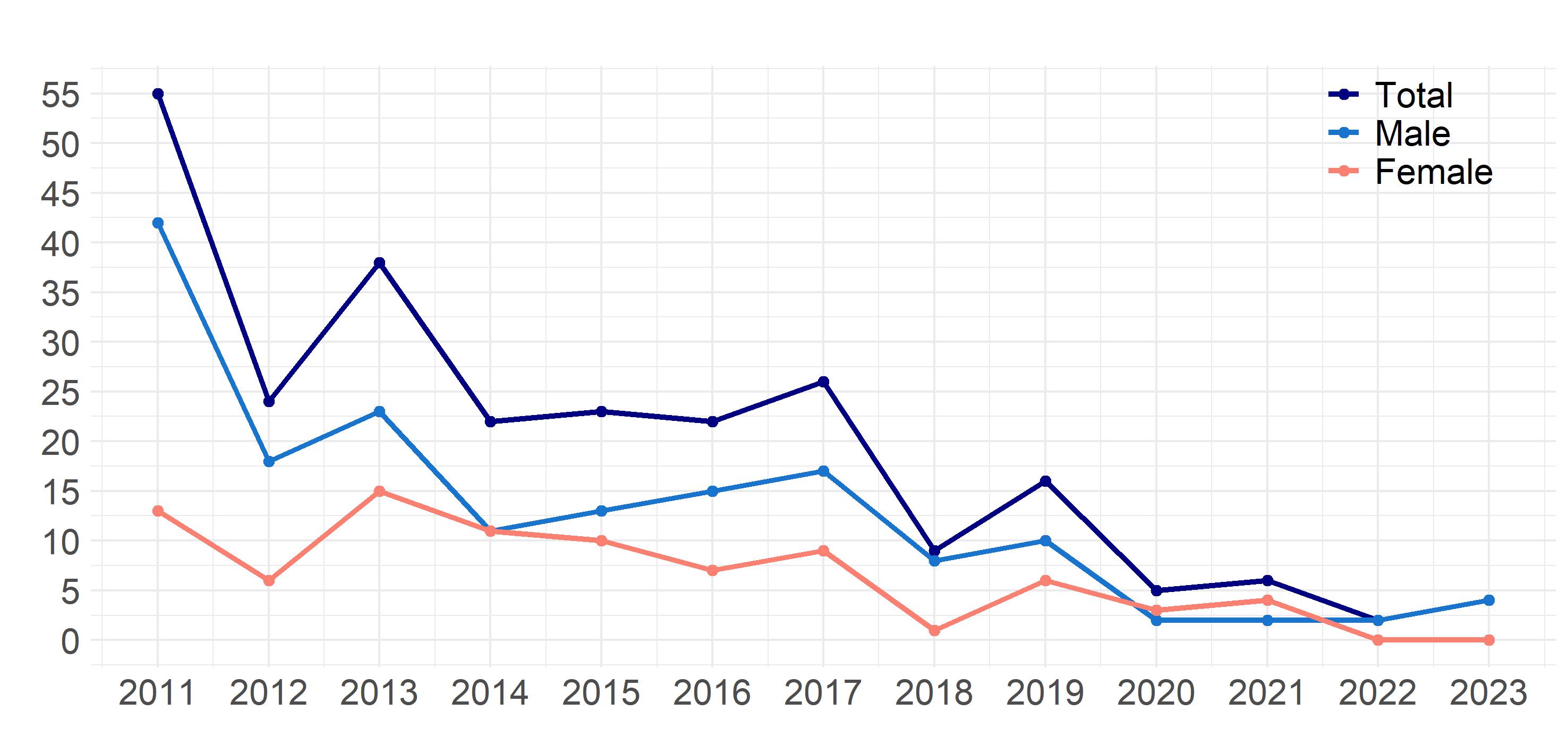}
   \caption{\small Number of suicides related to the Great East Japan Earthquake}
    \label{Earthquake}
\end{center}
\end{figure}

Focusing on the age factor in suicides, we examine the age group distributions for the most recent full-year data, 2022 (Reiwa 4)\footnote{Reiwa 4 refers to the fourth year of the Reiwa era in Japan.} and 2023 (Reiwa 5), as shown in Figure \ref{Age}.
The number of suicide deaths generally increases with age, peaking in the 50–59 age group for both genders in 2022 and 2023. Males consistently exhibit a significantly higher number of suicides compared to females across all age groups. Males are at higher risk of suicide, particularly in middle-aged and older age groups, especially from 40 to 69 years old. Although females have lower overall suicide numbers, they still face a significant risk in the 50–59 age group, with the 40–49 and 70–79 age groups following as the second-highest.

Figure \ref{Earthquake} depicts the trend in suicide death counts related to the Great East Japan Earthquake from 2011 to 2023, categorized by male, female, and total (which represents the sum of male and female counts). The significant psychological and social impact of the earthquake is evident in the elevated suicide death counts in 2011, particularly in the immediate aftermath.
The earthquake-related suicide death counts likely result from a complex interplay of psychological, social, and economic factors \cite{earthquake_2016, YABE2017}. The disaster caused severe emotional distress, loss of loved ones, displacement, economic instability, and overwhelming feelings of despair. All of these factors can contribute to an increased risk of suicide, especially among vulnerable populations.

In summary, our study on suicide death counts in Japan provides several key insights, including the significant influence of economic and social factors, the heightened uncertainty during crises, advancements in forecasting methods, as well as notable gender differences and age-related risks across various periods.

\section{Conclusion}
This paper explores the relationship between monthly suicide deaths in Japan and key economic and social factors by analyzing three exogenous variables: the unemployment rate, CPI, and CCI. In response to the COVID-19 pandemic, we have divided the study period into three distinct segments. The BSTS-ARX models, which incorporate both autoregressive terms and external economic indicators, consistently outperform competing models in capturing trends across these periods. The unemployment rate emerges as the most positively influential factor affecting suicide deaths, while CPI negatively impacts them. Conversely, CCI shows no significant effect during this specific time period.

The periodicity of suicide data in Japan reveals a clear seasonal trend, with suicide deaths generally higher in the spring, particularly in March and May that show the highest cumulative counts. March often sees the highest number of suicides, likely driven by factors such as increased workload from the fiscal year-end, stress from job transitions, relocations, school class changes, and significant changes in life circumstances.
Ministry of Health, Labour and Welfare of Japan designated March as Suicide Prevention Enhancement Month starting in 2010. It has continued its efforts to strengthen suicide prevention by raising public awareness and coordinating initiatives across various sectors. Mental disorders caused by environmental changes may contribute to suicides around May. In Japan, this is sometimes linked to `May disease' (gogatsu-byo), where stress and burnout arise after the initial excitement of new roles or environments, particularly following the start of the fiscal or academic year in April \cite{Tokyo_Mental_Health}.

We do not examine the risk of suicidal behavior in this study. However, the Ministry of Health, Labour and Welfare and the National Police Agency of Japan \cite{MoH} provide a summary of key contributing factors, including interpersonal relationship issues, economic and life problems, health issues, family issues, work-related challenges, and school-related concerns.
Based on the 2022 data, our findings show that males consistently exhibit a significantly higher number of suicides compared to females across all age groups. Males face a notably greater risk of suicide, particularly in middle and older age groups. However, females also show a considerable risk, especially within the 40–59 and 70–79 age groups. These conclusions are limited to the available data from 2022.

This study highlights the various factors influencing suicide in Japan, emphasizing the need for targeted, data-driven prevention strategies that take into account economic, social, gender, and age-related aspects. To effectively reduce suicides, it is also crucial to prioritize mental health support and care, particularly during March and the following high-risk months.
Japan's experience can offer valuable lessons to other countries grappling with similar challenges, making the study of its suicide time series not only important for national policy evaluation, but also for global public health.

\vspace{1cm}

\section*{Acknowledgement}
Cathy W.S. Chen’s research is supported by funding from the National Science and Technology Council, Taiwan (NSTC112-2118-M-035-001-MY3).

\vspace{1cm}

\section*{Data Availability Statement}
The datasets used in this study are publicly available from the following sources:
\begin{description}
    \item (a) Monthly suicide deaths in Japan from 2008 to 2024: \href{https://www.npa.go.jp/publications/statistics/safetylife/jisatsu.html}{National Police Agency}
    \item (b) Monthly unemployment rate in Japan from 2008 to 2024: \href{https://dashboard.e-stat.go.jp/en/timeSeriesResult?indicatorCode=0703010501010090000}{e-Stat Dashboard}
    \item (c) Monthly population in Japan from 2008 to March 2024: \href{https://dashboard.e-stat.go.jp/en/timeSeriesResult?indicatorCode=0703010501010090000}{e-Stat Dashboard}
    \item (d) Consumer Price Index (CPI) from 2008 to 2024: \href{https://www.e-stat.go.jp/en/dbview?sid=0003005865}{e-Stat}
    \item (e) Consumer Confidence Index (CCI) from 2008 to 2024: \href{https://www.esri.cao.go.jp/en/stat/shouhi/shouhi-e.html}{Economic and Social Research Institute}
\end{description}

\end{document}